\pdfoutput=1
\documentclass[11pt]{article}

\usepackage[T1]{fontenc}
\usepackage[utf8]{inputenc}
\usepackage{lmodern}
\usepackage{microtype}
\usepackage{amsmath,amssymb,bm}
\usepackage{booktabs}
\usepackage{graphicx}
\usepackage{xcolor}
\usepackage[left=1in,right=1in,top=0.88in,bottom=0.88in]{geometry}
\usepackage[authoryear,round]{natbib}
\usepackage[colorlinks=true,linkcolor=blue!60!black,citecolor=blue!60!black,urlcolor=blue!60!black]{hyperref}

\numberwithin{equation}{section}

\title{\vspace*{-1.5em}Capillary instability of incompressible Herschel--Bulkley free cylindrical jets: dynamic shielding, two-dimensional yield localization, and two-wave interference}

\author{
  Junjie Ren\thanks{Corresponding author. Email: \texttt{20230411133@stu.lzjtu.edu.cn}}\hspace{0.4em}
  and Zhepeng Wang
  \\[4pt]
  \small Lanzhou Jiaotong University, Lanzhou 730070, China
}

\date{\today}

\begin{document}
\maketitle

\begin{abstract}
We investigate the capillary instability of an incompressible Herschel--Bulkley (HB) free cylindrical jet driven by surface tension. A finite yield stress suppresses the classical infinitesimal Rayleigh--Plateau instability; onset and evolution therefore become a finite-amplitude, non-smooth free-boundary viscoplastic problem. Combining a single-mode energy formulation in the co-moving frame with a two-dimensional (2D) multimode variational inequality using a free even-power radial basis, we analyze static and dynamic stability across power-law indices $0 < n \le 3$ and unstable dimensionless wavenumbers $0 < \kappa < 1$. The zero-tangential-stress free-surface boundary condition dictates an extension-dominated flow and yields a leading-order nonlinear amplitude equation, from which four analytical scaling laws are derived: the static yield threshold, near-threshold growth time, subcritical inertial triggering boundary, and inertial--viscoplastic crossover generalized Ohnesorge number. In the amplitude-deficit phase plane, the multi-parameter dynamic criterion reduces to a single-parameter master equation depending only on $n$. The exponent $n = 2$ marks a qualitative transition in subcritical triggering: for $n > 2$, power-law viscous dissipation per unit displacement grows faster with velocity than perturbation kinetic energy, producing a finite maximum inertial penetration depth and an absolute dynamic shielding barrier at any fixed wavenumber. We then construct an incompressible, shear-free 2D even-power streamfunction basis and a Duvaut--Lions variational inequality, and establish the dynamic axial truncation criterion $M \gg \lfloor 1/\kappa \rfloor$ along with an $O(M^{-2})$ convergence bound toward the slender static threshold $\sqrt{3}$. Two-dimensional calculations show that as $\kappa$ increases, the internal yield front expands toward the free surface into an hourglass shape; the static threshold coefficient $C_y(\kappa)$ consequently rises monotonically from $\sqrt{3}$ to $1.96$. Near-threshold localized yielding excites rapidly decaying odd harmonics, shifts the onset velocity exponent from $1/n$ to $1/n + 1/2$, and moves the logarithmic growth-time boundary of localized viscoplastic onset from the single-mode value $n = 1$ to $n = 2$. Both $n > 2$ dynamic shielding and impact-rate rheological inversion persist under multimode coupling. For the beating interference of two individually subcritical waves, introducing the normalized capillary driving ratio $\Lambda$ collapses the $q = 3$ stability envelopes across wavenumbers to within $0.6\%$ relative error; the hydrostatic pressure shift invariance of incompressible flow eliminates supercritical stabilization for even integer ratios ($q = 2, 4$), non-integer rational ratios, and incommensurate ratios, whereas anti-phase odd-harmonic superposition ($q = 3$) raises the primary-wave threshold to approximately $1.15$ times its isolated value. Finally, body-fitted variable-boundary static calculations confirm that the fixed-domain model remains accurate to within $1.6\%$ relative error over $\kappa \in [0.30, 0.85]$ and fundamental dimensionless amplitude $\alpha_1 \le 0.10$, while revealing cancellation between curvature-driven destabilization and cross-sectional resistance at moderate amplitude as well as asymmetric neck-focused, bulge-diffuse yielding at large amplitude.
\end{abstract}

\section{Introduction}
\label{sec:intro}

The capillary breakup of a free liquid column into droplets is a classical problem in fluid mechanics. Exact linear Bessel-function dispersion relations were derived by \citet{Rayleigh1878,Rayleigh1892} for inviscid and creeping Newtonian columns, and an approximate viscous dispersion relation was obtained by \citet{Weber1931}; the linear stability theory is summarized in \citet{Chandrasekhar1961}. Weakly nonlinear third-order analyses by \citet{Yuen1968} and \citet{Lafrance1975} quantified the amplitude-dependent shift of the cutoff wavenumber and satellite-droplet formation, while \citet{Chaudhary1980a,Chaudhary1980b} demonstrated theoretically and experimentally that harmonic modulation and its relative phase control satellite generation. Subsequent work has addressed nonlinear jet evolution, self-similar pinch-off singularities, and aerodynamic breakup in Newtonian jets \citep{Eggers1993,Eggers1997,Lin2003,Eggers2008}. In industrial and biological settings, however, many extruded or jetted materials---including direct-ink-writing feedstocks, ceramic and cementitious pastes, hydrogels, and concentrated suspensions \citep{Lewis2006,MBarki2017,Nelson2019}---combine a finite yield stress with shear-rate-dependent viscosity \citep{Balmforth2014,Coussot2014,Bonn2017,Balmforth2025}. Such materials are commonly modeled by the incompressible Herschel--Bulkley (HB) constitutive law \citep{Herschel1926}, which reduces to the Bingham plastic in the $n = 1$ limit \citep{Bingham1922}.

A finite yield stress alters capillary stability qualitatively. In an idealized inelastic viscoplastic column, any perturbation whose amplitude lies below a finite static threshold induces von Mises equivalent stresses below the yield stress $\tau_y$ everywhere; the jet then translates uniformly as a rigid body and the infinitesimal linear Rayleigh--Plateau instability vanishes \citep{Coussot2005,Balmforth2010a,German2010,Shemilt2026}. Above threshold, the fluid separates into yielded flowing regions and unyielded rigid plugs divided by \textit{a priori} unknown yield surfaces \citep{Balmforth1999,Balmforth2025}. Because the constitutive stress is non-differentiable at zero strain rate, static locking criteria and time-dependent flow are formulated through the variational inequality of \citet{Duvaut1976} and solved by convex optimization or smooth regularization \citep{Frigaard2005,Glowinski2011,Saramito2017}.

Capillary thinning and breakup of non-Newtonian and viscoplastic filaments have been studied extensively, both theoretically and experimentally. For yield-free power-law fluids, \citet{Doshi2003} and \citet{Suryo2006} derived pinch-off scalings and similarity solutions for shear-thinning and shear-thickening threads (see also the capillary breakup extensional rheometry review by \citealp{McKinley2005}). In extensional filament experiments on concentrated colloidal and non-Brownian shear-thickening suspensions, \citet{Smith2010} and \citet{Roche2011} reported arrest of thinning, dilatant jamming, and brittle fracture at high extension rates. For yield-stress fluids, \citet{Coussot2005} studied gravity-driven extensional yielding and dripping of viscoplastic columns; \citet{Niedzwiedz2009}, \citet{German2010}, \citet{Martinie2013}, \citet{Aytouna2013}, and \citet{Louvet2014} investigated extensional yield criteria, necking dynamics, and nonlocal rheological effects in capillary breakup, droplet formation, and liquid-bridge pinch-off experiments. Using slender-filament asymptotics, \citet{Balmforth2010a,Balmforth2010b} derived one-dimensional extensional equations for Bingham and HB threads, obtaining the slender static yield threshold $\alpha_c^{\mathrm{slender}} = \frac{\sqrt{3}}{1-\kappa^2}Y$ (where $\kappa$ is the dimensionless wavenumber and $Y$ is the plastocapillary number) and tracking droplet and bridge evolution. More recent studies have examined laser-induced nozzle-free viscoplastic jetting \citep{Jalaal2019}, capillary instability of viscoplastic films inside tubes \citep{Shemilt2022}, plastocapillary arrest of extruded filaments on substrates \citep{vanderKolk2023}, and elastoviscoplastic filament stretching and elastic Rayleigh--Plateau instability when sub-yield elasticity is retained \citep{Moschopoulos2023,Shemilt2026}.

For free cylindrical HB jets with general power-law index ($n \neq 1$) and non-slender wavenumbers ($\kappa = k R_0 = O(1)$), four basic questions remain open. First, when an initially subcritical amplitude is accompanied by a finite initial velocity perturbation, the dependence of the dynamic triggering boundary on $n$, the generalized Ohnesorge number $Oh_n$, $\kappa$, and $Y$ has not been systematically established. In particular, the competition between kinetic energy and power-law dissipation in the strong shear-thickening regime ($n > 2$; see \citealp{Brown2014,Wyart2014}) remains unexplored. Second, slender theory assumes $\kappa \ll 1$ and neglects radial shear, whereas a single-mode energy approximation enforces yielding over the full wavelength and introduces a $4/\pi$ plastic upper-bound factor; at $\kappa = O(1)$, the evolution of the 2D yield front with wavenumber, the convergence rate of modal truncation toward the exact threshold, and the modification of near-threshold onset scalings and growth-time bifurcations by localized yielding require a 2D formulation. Third, it remains to be determined whether the dynamic shielding predicted by a single-mode model survives when higher harmonics evolve freely, and how yield stress and incompressibility govern beating breakdown or anti-phase stabilization when two individually subcritical waves are superposed, in contrast to Newtonian harmonic modulation \citep{Chaudhary1980a,Chaudhary1980b}. Fourth, the quantitative accuracy of the fixed-cylinder, small-slope approximation at finite fundamental dimensionless amplitudes ($\alpha_1 \sim 0.1\text{--}0.4$) and the resulting crest--trough yielding asymmetry require calibration against a body-fitted variable-boundary solver.

The paper is organized as follows. Section~\ref{sec:formulation} formulates the axisymmetric free HB jet equations, the co-moving coordinate description, and extension-dominated slender mechanics. Section~\ref{sec:single_mode} derives the single-mode leading-order energy equation, four analytical scaling laws, the amplitude-deficit phase plane, and the single-parameter master reduction, analyzing the $n = 2$ dynamic shielding transition and stability diagrams. Section~\ref{sec:multimode_framework} constructs the 2D multimode streamfunction using a free even-power radial basis and an unregularized variational inequality, and establishes the dynamic truncation criterion together with the $O(M^{-2})$ static convergence estimate. Section~\ref{sec:results} presents 2D static convex optimization, stiff multimode dynamics, and body-fitted variable-boundary results covering non-slender yield fronts, near-threshold localization, multimode shielding, two-wave beating diagrams, and finite-amplitude error calibration. Section~\ref{sec:conclusions} summarizes the physical findings, discusses the connection between ideal $n > 2$ shielding and real finite-window shear-thickening suspensions, and outlines model limitations. Appendices~\ref{app:validity}--\ref{app:body_fitted} provide full-wavenumber accuracy checks, explicit mass matrices and numerical details, elementary convergence proofs, and the body-fitted variational operator.

\section{Governing equations and extension-dominated free-jet mechanics}
\label{sec:formulation}

\subsection{Base state, constitutive law, and co-moving frame}
Consider an infinitely long incompressible cylindrical jet of HB fluid with unperturbed radius $R_0$, density $\rho$, and surface tension $\gamma$, translating axially at uniform speed $U_0$ in a quiescent ambient gas. We assume a small gas Weber number, $We_g \equiv \rho_g U_0^2 R_0 / \gamma \ll 1$ (where $\rho_g$ is the ambient gas density), so that aerodynamic shear and drag are negligible \citep{Lin2003,Eggers2008}; gravity is also omitted. In cylindrical coordinates $(r, \theta, z)$, small-amplitude non-axisymmetric perturbations with azimuthal wavenumber $m_\theta \ge 1$ produce a surface-energy change proportional to $(m_\theta^2 + k^2 R_0^2 - 1)A^2 > 0$ and are strictly stabilized by capillarity \citep{Rayleigh1878,Chandrasekhar1961}. We therefore restrict attention to axisymmetric swirl-free flow with velocity $\bm{u} = (u_r, 0, u_z)$ ($u_\theta = 0,\ \partial_\theta = 0$).

Let $\dot{\bm{\gamma}} = \nabla\bm{u} + (\nabla\bm{u})^{\mathrm{T}}$ denote the rate-of-strain tensor, with second invariant
\begin{equation}
\dot{\gamma} = \sqrt{\frac{1}{2}\dot{\bm{\gamma}}:\dot{\bm{\gamma}}}
= \sqrt{2\left(\frac{\partial u_r}{\partial r}\right)^2 + 2\left(\frac{u_r}{r}\right)^2 + 2\left(\frac{\partial u_z}{\partial z}\right)^2 + \left(\frac{\partial u_r}{\partial z} + \frac{\partial u_z}{\partial r}\right)^2}.
\label{eq:gammadot}
\end{equation}
Writing the von Mises equivalent deviatoric stress as $\tau_{\mathrm{eq}} = \sqrt{\frac{1}{2}\bm{\tau}:\bm{\tau}}$, the three-dimensional incompressible HB constitutive equation takes the form \citep{Bingham1922,Herschel1926,Oldroyd1947}
\begin{equation}
\begin{cases}
\displaystyle \bm{\tau} = \left(\frac{\tau_y}{\dot{\gamma}} + K\dot{\gamma}^{n-1}\right)\dot{\bm{\gamma}}, & \tau_{\mathrm{eq}} > \tau_y \quad (\dot{\gamma} > 0), \\[8pt]
\dot{\bm{\gamma}} = \bm{0}, & \tau_{\mathrm{eq}} \le \tau_y,
\end{cases}
\label{eq:hb}
\end{equation}
where $\tau_y$ is the yield stress, $K$ is the consistency index, and $n > 0$ is the flow behavior index ($0 < n < 1$ shear-thinning, $n = 1$ Bingham plastic, and $n > 1$ shear-thickening). The local viscoplastic dissipation rate per unit volume is
\begin{equation}
\Phi = \frac{1}{2}\bm{\tau}:\dot{\bm{\gamma}} = \tau_y\dot{\gamma} + K\dot{\gamma}^{n+1}.
\label{eq:diss_density}
\end{equation}

In the absence of external drag, Galilean invariance allows us to shift to the co-moving axial coordinate $\tilde{z} \equiv z - U_0 t$, eliminating $U_0$ from the intrinsic perturbation dynamics. Introducing the wave phase $\vartheta(z, t) \equiv k\tilde{z} = k(z - U_0 t)$, where $k$ is the axial wavenumber, $L = 2\pi/k$ is the wavelength, and $\kappa \equiv k R_0$ is the dimensionless wavenumber, we write a monochromatic axisymmetric free surface as
\begin{equation}
R(z, t) = \bar{R}(t) + A(t)\cos\vartheta,
\qquad
\bar{R}(t) = \sqrt{R_0^2 - \frac{A(t)^2}{2}} = R_0 - \frac{A(t)^2}{4R_0} + O\!\left(\frac{A^4}{R_0^3}\right),
\label{eq:interface}
\end{equation}
where $\alpha(t) \equiv A(t)/R_0$ is the dimensionless amplitude and the adjusted mean radius $\bar{R}(t)$ preserves the exact volume $\pi R_0^2 L$ per wavelength.

\subsection{Free-surface boundary conditions and slender extensional mechanics}
The axisymmetric radial and axial momentum equations without swirl or gravity are
\begin{align}
\rho\left(\frac{\partial u_r}{\partial t} + u_r\frac{\partial u_r}{\partial r} + u_z\frac{\partial u_r}{\partial z}\right) &= -\frac{\partial p}{\partial r} + \frac{1}{r}\frac{\partial(r\tau_{rr})}{\partial r} - \frac{\tau_{\theta\theta}}{r} + \frac{\partial\tau_{rz}}{\partial z}, \label{eq:mom_r}\\
\rho\left(\frac{\partial u_z}{\partial t} + u_r\frac{\partial u_z}{\partial r} + u_z\frac{\partial u_z}{\partial z}\right) &= -\frac{\partial p}{\partial z} + \frac{1}{r}\frac{\partial(r\tau_{rz})}{\partial r} + \frac{\partial\tau_{zz}}{\partial z}, \label{eq:mom_z}
\end{align}
where $p$ is the hydrostatic pressure, the deviatoric stress is traceless ($\tau_{rr} + \tau_{\theta\theta} + \tau_{zz} = 0$), and axisymmetry requires $u_r = 0$, $\tau_{rz} = 0$, and $\partial_r u_z = 0$ at $r = 0$. Denoting $R_z \equiv \partial_z R$ and $R_{zz} \equiv \partial_z^2 R$, the outward unit normal and tangent vectors are $\bm{n} = (1, 0, -R_z)/\sqrt{1+R_z^2}$ and $\bm{t} = (R_z, 0, 1)/\sqrt{1+R_z^2}$. Writing $\bm{\sigma} = -p\bm{I} + \bm{\tau}$ for the Cauchy stress tensor, vanishing tangential shear stress ($\bm{t}\cdot\bm{\sigma}\cdot\bm{n} = 0$) and normal capillary stress balance ($\bm{n}\cdot\bm{\sigma}\cdot\bm{n} = -\gamma\kappa_{\mathrm{cur}}$) on $r = R(z, t)$ yield the exact interfacial conditions \citep{Eggers1997,Eggers2008}
\begin{align}
\tau_{rz}\Big|_{r=R} &= \frac{R_z}{1 - R_z^2}\bigl(\tau_{zz} - \tau_{rr}\bigr)\Big|_{r=R}, \label{eq:bc_tan}\\
p\Big|_{r=R} &= \gamma\kappa_{\mathrm{cur}} + \frac{\tau_{rr} - R_z^2\tau_{zz}}{1 - R_z^2}\Big|_{r=R},
\qquad \kappa_{\mathrm{cur}} = \frac{1}{R\sqrt{1+R_z^2}} - \frac{R_{zz}}{(1+R_z^2)^{3/2}}. \label{eq:bc_nor}
\end{align}

In the slender-jet limit ($\epsilon \equiv R_0/L \ll 1$), let $U$ and $\Sigma$ denote characteristic scales for axial velocity and normal deviatoric stress; continuity then gives $u_r \sim \epsilon U$. Unlike no-slip pipe flow, the free-surface tangential condition \eqref{eq:bc_tan} with $R_z \sim \epsilon$, combined with $\tau_{rz}(0) = 0$ on the axis, enforces $\tau_{rz} = O(\epsilon\Sigma)$ across the entire cross-section. Coaxiality of stress and strain rate gives
\begin{equation}
\frac{\dot{\gamma}_{rz}}{\dot{\gamma}_{zz}} = \frac{\tau_{rz}}{\tau_{zz}} = O(\epsilon)
\quad\Longrightarrow\quad
\frac{\partial u_z}{\partial r} + \frac{\partial u_r}{\partial z} = O\!\left(\epsilon^2\frac{U}{R_0}\right).
\end{equation}
Because $\partial_z u_r \sim \epsilon^2 U/R_0$, it follows that $\partial_r u_z = O(\epsilon^2 U/R_0)$, so the axial velocity is radially uniform to leading order:
\begin{equation}
u_z(r,z,t) = \bar{u}_z(z,t) + O(\epsilon^2 U),
\qquad
u_r(r,z,t) = -\frac{r}{2}\frac{\partial \bar{u}_z}{\partial z} + O(\epsilon^3 U).
\label{eq:slender_vel}
\end{equation}
A shear-free slender jet therefore deforms primarily by axial extension and radial contraction, with radial shear entering at higher order. The leading strain-rate components are $\dot{\gamma}_{zz} = 2\partial_z\bar{u}_z$, $\dot{\gamma}_{rr} = \dot{\gamma}_{\theta\theta} = -\partial_z\bar{u}_z$, and $\dot{\gamma}_{rz} = O(\epsilon\partial_z\bar{u}_z)$, giving $\dot{\gamma} = \sqrt{3}\,|\partial_z\bar{u}_z| + O(\epsilon^2)$ from \eqref{eq:gammadot}. Defining the effective extensional (Trouton) stress $\sigma_E \equiv \tau_{zz} - \tau_{rr} = \frac{3}{2}\tau_{zz}$, we obtain to leading order
\begin{equation}
\begin{cases}
\displaystyle \sigma_E = \sqrt{3}\,\tau_y\operatorname{sgn}\!\left(\frac{\partial \bar{u}_z}{\partial z}\right) + 3^{\frac{n+1}{2}} K\left|\frac{\partial \bar{u}_z}{\partial z}\right|^{n-1}\frac{\partial \bar{u}_z}{\partial z}, & |\sigma_E| > \sqrt{3}\,\tau_y, \\[10pt]
\displaystyle \frac{\partial \bar{u}_z}{\partial z} = 0, & |\sigma_E| \le \sqrt{3}\,\tau_y.
\end{cases}
\label{eq:sigmaE}
\end{equation}
The von Mises factor $\sqrt{3}$ relating extensional and shear yield stresses has been verified in step-extension experiments on soft yield-stress filaments \citep{Martinie2013}.

In the radial momentum equation~\eqref{eq:mom_r}, inertia and $\partial_z\tau_{rz}$ are both $O\bigl(\epsilon^2\max(\Sigma, \rho U^2)/R_0\bigr)$, while axisymmetry gives $\tau_{rr} = \tau_{\theta\theta}$ independent of $r$; hence $\partial_r p = O\bigl(\epsilon^2\max(\Sigma, \rho U^2)/R_0\bigr)$. Whether the flow is viscous- or inertia-dominated, the pressure is radially uniform to leading order and equals its interfacial value, $p(z, t) = \gamma\kappa_{\mathrm{cur}}(z, t) + \tau_{rr}(z, t) + O\bigl(\epsilon^2\max(\Sigma, \rho U^2)\bigr)$. In the axial equation~\eqref{eq:mom_z}, radial advection $u_r\partial_r u_z = O(\epsilon^3 U^2/R_0)$ is smaller by $O(\epsilon^2)$ than axial advection $u_z\partial_z u_z = O(\epsilon U^2/R_0)$, whereas pressure and stress gradients are $O(\epsilon\Sigma/R_0)$. Multiplying \eqref{eq:mom_z} by $r$, integrating over $r \in [0, R]$, and applying $\tau_{rz}(0) = 0$ and $\tau_{rz}(R) = R_z\sigma_E + O(\epsilon^3\Sigma)$ yields the slender HB jet equations \citep{Balmforth2010a}:
\begin{align}
\frac{\partial(R^2)}{\partial t} + \frac{\partial(R^2 \bar{u}_z)}{\partial z} &= 0, \label{eq:slender_mass}\\
\rho\left(\frac{\partial \bar{u}_z}{\partial t} + \bar{u}_z\frac{\partial \bar{u}_z}{\partial z}\right) &= -\gamma\frac{\partial\kappa_{\mathrm{cur}}}{\partial z} + \frac{1}{R^2}\frac{\partial}{\partial z}\bigl(R^2\sigma_E\bigr). \label{eq:slender_mom}
\end{align}

\subsection{Static yield threshold in the slender limit}
Using the geometric identity $R^2\partial_z\kappa_{\mathrm{cur}} = -\partial_z\bigl[R(1+R_z^2)^{-1/2} + R^2 R_{zz}(1+R_z^2)^{-3/2}\bigr]$, multiplying \eqref{eq:slender_mom} by $R^2$ at static onset ($\bar{u}_z \to 0,\ \partial_t\bar{u}_z \to 0$), and integrating once in $z$ yields axial force balance: $R^2\sigma_E + \gamma\bigl[R(1+R_z^2)^{-1/2} + R^2 R_{zz}(1+R_z^2)^{-3/2}\bigr] = F_0$. Substituting the small-amplitude profile \eqref{eq:interface} and expanding to $O(A)$ (with $C_0 = F_0 - \gamma R_0$; at onset $\sigma_E = O(A)$, so $R^2\sigma_E$ linearizes to $R_0^2\sigma_E$), we find
\begin{equation}
R_0^2\,\sigma_E(z) = C_0 - \gamma(1 - \kappa^2)A\cos\vartheta + O\!\left(\frac{\gamma A^2}{R_0}\right).
\label{eq:static_force}
\end{equation}
Rigidity requires $|\sigma_E| \le \sqrt{3}\,\tau_y$ everywhere. By incompressible continuity, tensile yielding at the trough ($\vartheta = \pi,\ \sigma_E = +\sqrt{3}\tau_y$) and compressive yielding at the crest ($\vartheta = 0,\ \sigma_E = -\sqrt{3}\tau_y$) occur simultaneously. Subtracting these two limits eliminates $C_0$ and recovers the slender static critical amplitude \citep{Balmforth2010a},
\begin{equation}
\alpha_c^{\mathrm{slender}} = \frac{\sqrt{3}}{1 - \kappa^2}\,Y,
\qquad
Y \equiv \frac{\tau_y R_0}{\gamma},
\label{eq:Ac_slender}
\end{equation}
where $Y$ is the plastocapillary number. For $\alpha > \alpha_c^{\mathrm{slender}}$, yielding is confined to finite axial intervals around crests and troughs while the nodal regions translate rigidly with $\partial_z\bar{u}_z = 0$ (Appendix~\ref{app:validity}). At non-slender wavenumbers $\kappa = O(1)$, the slender expansion breaks down, motivating the energy model below and the 2D multimode framework in Section~\ref{sec:multimode_framework}.

\section{Single-mode theory: scaling laws and phase-plane topology}
\label{sec:single_mode}

\subsection{Leading-order energy equation and nondimensionalization}
For the monochromatic traveling surface \eqref{eq:interface}, we take a radially uniform axial perturbation velocity $u_z = U_0 + u_z^{(1)}(z, t)$. Imposing incompressibility, $u_r(0) = 0$, the linearized kinematic condition $u_r(R_0) = \partial_t R + U_0\partial_z R = \dot{A}\cos\vartheta$, and zero mean perturbation flux gives the linear velocity field
\begin{equation}
u_z = U_0 - \frac{2\dot{A}}{\kappa}\sin\vartheta,
\qquad
u_r = \frac{r}{R_0}\,\dot{A}\cos\vartheta.
\label{eq:vel_1m}
\end{equation}
Over one wavelength $L = 2\pi/k$, the base-flow kinetic energy $\frac{1}{2}\rho\pi R_0^2 L U_0^2$ is constant by volume conservation, and the base--perturbation cross term vanishes identically to all orders in $A$ by periodic axial momentum conservation (Appendix~\ref{app:validity}). To $O(A^2)$, the perturbation kinetic energy and volume-conserving surface-energy change are
\begin{equation}
\Delta E_k = \frac{\rho\pi L}{k^2}\,D(\kappa)\,\dot{A}^2,
\qquad
\Delta E_s = \frac{\pi\gamma L}{2 R_0}(\kappa^2 - 1)A^2,
\qquad
D(\kappa) \equiv 1 + \frac{\kappa^2}{8}.
\label{eq:Ek_Es_1m}
\end{equation}
Surface tension drives instability only for $0 < \kappa < 1$, where $\Delta E_s < 0$.

Substituting the dominant extensional strain rate $\dot{\gamma}_0(\vartheta) = \frac{2\sqrt{3}}{R_0}|\dot{A}|\,|\cos\vartheta|$ from \eqref{eq:vel_1m} into the dissipation density \eqref{eq:diss_density} and integrating over the fixed cylinder of length $L$ gives the plastic and power-law viscous dissipation rates $W = W_y + W_v$ (integrable at the nodes $\cos\vartheta = 0$ for every $n > 0$ since $n + 1 > 1$):
\begin{equation}
W_y = 4\sqrt{3}\,R_0 L\,\tau_y|\dot{A}|,
\qquad
W_v = \pi R_0^2 L\,K\left(\frac{2\sqrt{3}}{R_0}|\dot{A}|\right)^{n+1} I_{n+1},
\qquad
I_{n+1} \equiv \frac{1}{\sqrt{\pi}}\frac{\Gamma\!\left(\frac{n+2}{2}\right)}{\Gamma\!\left(\frac{n+3}{2}\right)}.
\label{eq:Wy_Wv}
\end{equation}
Enforcing global energy balance $\frac{\mathrm{d}}{\mathrm{d}t}(\Delta E_k + \Delta E_s) = -W$, we scale time by the Rayleigh capillary--inertial scale $t_c \equiv \sqrt{\rho R_0^3/\gamma}$ with $T \equiv t/t_c$ (primes denoting $\mathrm{d}/\mathrm{d}T$), define $\alpha \equiv A/R_0$, and introduce the plastocapillary number $Y$ and generalized Ohnesorge number $Oh_n$:
\begin{equation}
Y \equiv \frac{\tau_y R_0}{\gamma},
\qquad
Oh_n \equiv \frac{K\,t_c^{-n}}{\gamma/R_0} = \frac{K}{\rho^{n/2}\,\gamma^{1-n/2}\,R_0^{(3n-2)/2}}.
\label{eq:dimless_nums}
\end{equation}
Note that $Oh_n = \eta_{\mathrm{app}}(t_c^{-1})/\sqrt{\rho\gamma R_0}$ is the Ohnesorge number evaluated using the power-law apparent viscosity $\eta_{\mathrm{app}}(\dot{\gamma}) \equiv K\dot{\gamma}^{n-1}$ at the intrinsic capillary--inertial strain rate $t_c^{-1}$. The single-mode dimensionless nonlinear amplitude equation follows as
\begin{equation}
\alpha'' = \omega_0^2(\kappa)\,\alpha - \Bigl[\mu_y(\kappa, Y) + \mu_v(\kappa, n, Oh_n)\,|\alpha'|^n\Bigr]\operatorname{sgn}(\alpha'),
\label{eq:ode_nd}
\end{equation}
subject to rigid locking ($\alpha' \equiv 0$) whenever $\alpha' = 0$ and $|\alpha| \le \alpha_c$. The three dimensionless coefficients are
\begin{equation}
\omega_0^2(\kappa) = \frac{\kappa^2(1-\kappa^2)}{2D(\kappa)},
\quad
\mu_y(\kappa, Y) = \frac{2\sqrt{3}\,\kappa^2}{\pi D(\kappa)}\,Y,
\quad
\mu_v(\kappa, n, Oh_n) = \frac{(2\sqrt{3})^{n+1} I_{n+1}\,\kappa^2}{2D(\kappa)}\,Oh_n.
\label{eq:coeffs}
\end{equation}

In the Newtonian limit ($\tau_y = 0,\ n = 1,\ K = \mu,\ I_2 = 1/2$), the dimensional form of \eqref{eq:ode_nd} becomes $\ddot{A} + \frac{3\mu k^2}{\rho D}\dot{A} - \frac{\gamma k^2(1-\kappa^2)}{2\rho R_0 D}A = 0$, whose damping coefficient $3\mu k^2/\rho$ matches \citet{Weber1931}. In the inviscid limit, $\sigma^2 = \frac{\gamma}{\rho R_0^3}\frac{\kappa^2(1-\kappa^2)}{2(1+\kappa^2/8)}$ agrees with the exact Bessel dispersion relation $\frac{\gamma}{\rho R_0^3}\kappa(1-\kappa^2)I_1(\kappa)/I_0(\kappa)$ of \citet{Rayleigh1878} through $O(\kappa^4)$, with a relative error in $\sigma$ of $0.06\%$ at $\kappa = 0.70$. Full-wavenumber checks for the creeping Stokes limit and self-similar non-Newtonian radial profiles are given in Appendix~\ref{app:validity}, with relative errors below $0.6\%$ throughout.

\subsection{Four analytical scaling laws and the \texorpdfstring{$n = 2$}{n=2} dynamic shielding transition}
Four analytical scaling laws follow directly from \eqref{eq:ode_nd}.

First, requiring $\alpha'' > 0$ along the growing branch ($\alpha' \to 0^+$) gives the single-mode static yield threshold
\begin{equation}
\alpha_c(\kappa, Y) = \frac{\mu_y}{\omega_0^2} = \frac{4\sqrt{3}}{\pi}\,\frac{Y}{1 - \kappa^2}.
\label{eq:scale_Ac}
\end{equation}
This threshold is independent of $Oh_n$ and $n$, shares the exact parameter scaling of \eqref{eq:Ac_slender}, and exceeds the slender value by the geometric factor $4/\pi \approx 1.273$. This excess reflects the kinematic constraint of a single sinusoidal velocity mode forcing the nodal regions to yield, corresponding to a Rayleigh--Ritz plastic upper bound \citep{Chaparian2017}.

\begin{figure}[htbp]
\centering
\includegraphics[width=0.96\textwidth]{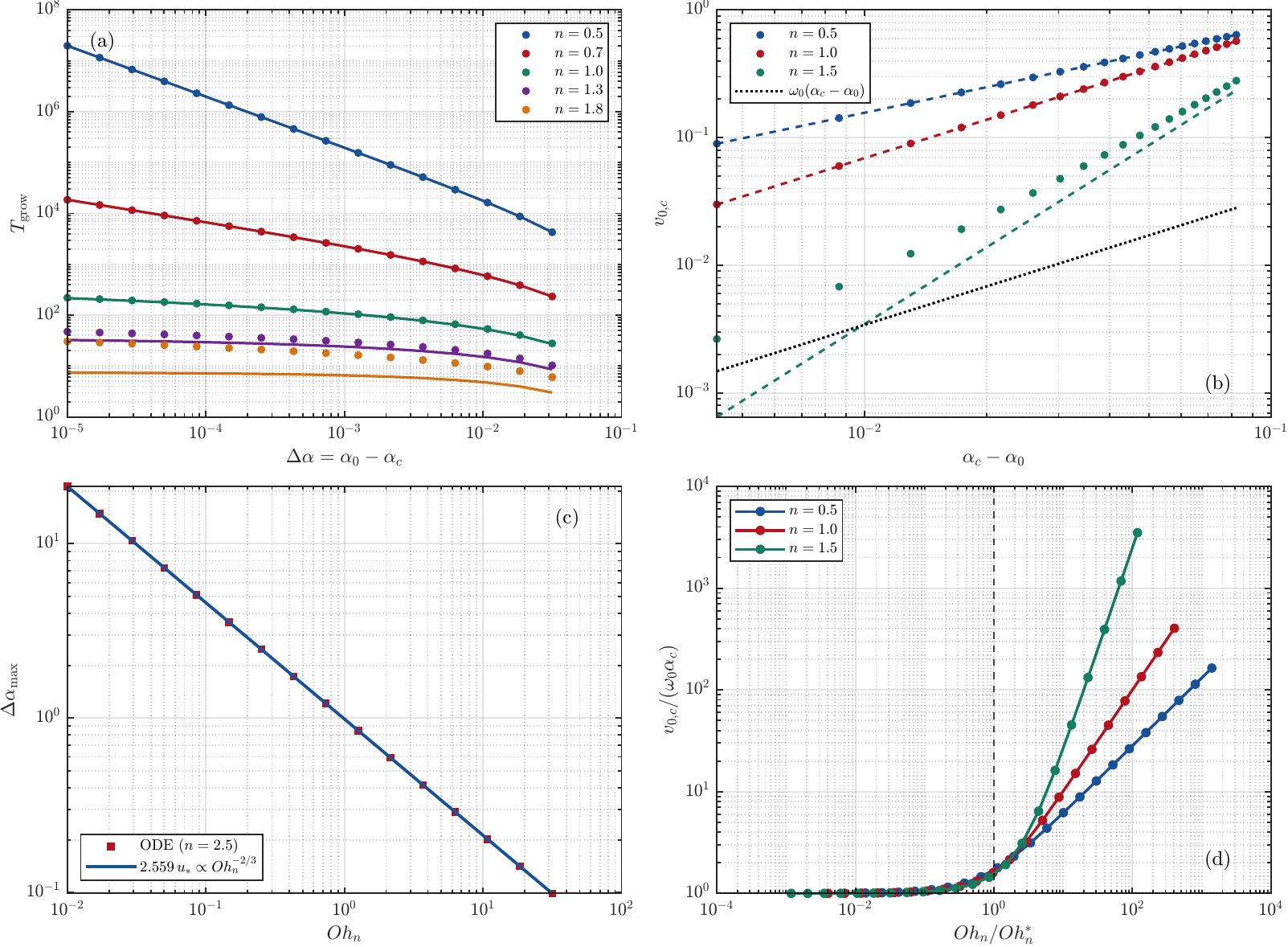}
\caption{Numerical verification of the four single-mode scaling laws at $\kappa = 0.70$ and $Y = 0.020$: (a) near-threshold growth-time trifurcation ($Oh_n = 2.0,\ s_f = 0.10$), where colored circles denote full second-order ODE solutions and matching solid curves show pure viscoplastic expressions; (b) subcritical triggering velocity $v_{0,c}$ ($Oh_n = 5.0$), comparing ODE circles against viscoplastic power-law asymptotes (colored dashed lines) and the inviscid limit $\omega_0(\alpha_c - \alpha_0)$ (black dotted line); (c) maximum inertial penetration depth $\Delta\alpha_{\max} \propto Oh_n^{-2/3}$ at $n = 2.5$, comparing ODE squares with the analytical scaling $2.559\,u_*$ (blue solid line); (d) collapse across $Oh_n / Oh_n^*$ ($\alpha_0 = 0$), where the vertical black dashed line $Oh_n / Oh_n^* = 1$ separates the inertial plateau (left) from viscoplastic branches (right).}
\label{fig:scaling_verify}
\end{figure}

Second, for a slightly supercritical initial amplitude ($\alpha(0) = \alpha_c + \Delta\alpha,\ 0 < \Delta\alpha \ll \alpha_c$, $\alpha'(0) = 0^+$), the quasi-steady viscoplastic balance for the excess amplitude $s \equiv \alpha - \alpha_c > 0$ reads $\mathrm{d}s/\mathrm{d}T = C s^{1/n}$, where $C = (\omega_0^2/\mu_v)^{1/n} \propto Oh_n^{-1/n}$. Integrating from $\Delta\alpha$ to a target excess amplitude $s_f \equiv \alpha_f - \alpha_c \gg \Delta\alpha$ yields three growth-time regimes:
\begin{equation}
T_{\mathrm{grow}} \sim
\begin{cases}
\displaystyle \frac{n}{1-n}\,C^{-1}\,(\Delta\alpha)^{-\frac{1-n}{n}}, & 0 < n < 1, \\[10pt]
\displaystyle C^{-1}\ln\!\left(\frac{s_f}{\Delta\alpha}\right), & n = 1, \\[10pt]
\displaystyle \frac{n}{n-1}\,C^{-1}\,s_f^{\frac{n-1}{n}}, & n > 1.
\end{cases}
\label{eq:scale_Tgrow}
\end{equation}
Shear-thinning jets ($n < 1$) exhibit an algebraically diverging latency near threshold, Bingham jets ($n = 1$) diverge logarithmically, and shear-thickening jets ($n > 1$) start up in finite time under the pure viscoplastic approximation. Evaluating the ratio of inertia to capillary driving along this quasi-steady branch yields $\alpha''/(\omega_0^2 s) = \frac{1}{n}(s/u_*)^{2(1-n)/n}$, where $u_* = \omega_0^{-\frac{n-2}{n-1}}\mu_v^{-\frac{1}{n-1}}$ (defined formally in the next subsection). For $0 < n < 1$, this ratio vanishes as $s \to 0^+$, so the viscoplastic balance becomes exact near threshold. For $n > 1$, inertia dominates over viscous resistance when $s \ll u_*$, adding a weak logarithmic inertial startup delay $\Delta T_{\mathrm{in}} \sim \omega_0^{-1}\ln(2u_*/\Delta\alpha)$ to the full second-order dynamics; this accounts for the systematic upward offset of the $n = 1.3$ and $1.8$ numerical data above the pure viscoplastic curves in Figure~\ref{fig:scaling_verify}(a). The exponent $1/n$ in \eqref{eq:scale_Tgrow} assumes full-wavelength yielding; once yielding localizes into narrow crest and trough hinges of width $\ell_y \sim (\Delta\alpha)^{1/2}$, continuity gives $V \sim \ell_y(\Delta\alpha)^{1/n} \sim (\Delta\alpha)^{1/n + 1/2}$, shifting the velocity exponent by $+1/2$ and moving the logarithmic growth-time boundary for localized viscoplastic onset from $n = 1$ to $n = 2$ (Section~\ref{subsec:mm_laws}).

Third, when the initial amplitude is subcritical ($0 \le \alpha_0 < \alpha_c$) with positive initial velocity $v_0 = \alpha'_0 > 0$, trajectories in the $(\alpha, v)$ phase plane ($v \equiv \alpha'$) satisfy $v\,\mathrm{d}v/\mathrm{d}\alpha = -\omega_0^2(\alpha_c - \alpha) - \mu_v v^n$. In the inviscid limit ($Oh_n \ll 1$), the critical triggering velocity that just reaches $(\alpha_c, 0)$ is linear, $v_{0,c} \approx \omega_0(\alpha_c - \alpha_0)$. In the viscoplastic limit ($Oh_n \gg 1$), the high-speed penetration integral $\Delta\alpha_{\mathrm{high}} = \frac{1}{\mu_v}\int_{v_1}^{v_0} v^{1-n}\,\mathrm{d}v$ undergoes a transition at $n = 2$. For $0 < n < 2$, the integral diverges as $v_0 \to \infty$ and the critical velocity obeys
\begin{equation}
v_{0,c} \sim \Bigl[(2-n)\,\mu_v\,(\alpha_c - \alpha_0)\Bigr]^{\frac{1}{2-n}} \propto \Bigl[Oh_n\,(\alpha_c - \alpha_0)\Bigr]^{\frac{1}{2-n}},
\label{eq:scale_v0_visc}
\end{equation}
with exponent below unity for $n < 1$ (easier impact triggering) and steeper growth for $1 < n < 2$. At the critical transition $n = 2$, the high-speed integral is logarithmic, yielding an exponential triggering law $v_{0,c} \propto v_*\exp\bigl[\mu_v(\alpha_c - \alpha_0)\bigr]$ with $v_* = \omega_0/\mu_v$ (the $n = 2$ specialization of the velocity scale defined below). For $n > 2$, the integral converges as $v_0 \to \infty$, giving a finite maximum inertial penetration depth:
\begin{equation}
\Delta\alpha_{\max} \sim \omega_0^{-\frac{n-2}{n-1}}\,\mu_v^{-\frac{1}{n-1}} \propto Oh_n^{-\frac{1}{n-1}}.
\label{eq:scale_shield}
\end{equation}
This transition stems from the competition between kinetic energy ($O(v^2)$) and power-law viscous work per unit displacement ($O(v^n)$). For $n > 2$, resistance outpaces kinetic energy so that excess momentum from high-speed impact is dissipated over a vanishing initial displacement. Whenever $\alpha_c - \alpha_0 > \Delta\alpha_{\max}$, the jet decelerates and arrests before reaching $\alpha_c$ for any finite initial velocity, establishing absolute dynamic shielding (its physical correspondence to finite-window shear-thickening suspensions is discussed in Section~\ref{sec:conclusions}; cf.~\citealp{Brown2014}).

Fourth, balancing inertial restoring forces against power-law damping at $\alpha \sim \alpha_c$ and $v \sim \omega_0\alpha_c$ ($\omega_0^2\alpha_c = \mu_v(\omega_0\alpha_c)^n$) yields the crossover generalized Ohnesorge number separating inertia-dominated from viscoplastic-dominated triggering:
\begin{equation}
Oh_n^* \equiv \frac{2 D(\kappa)}{(2\sqrt{3})^{n+1} I_{n+1}\,\kappa^2}\,\omega_0^{2-n}\,\alpha_c^{1-n}
\propto D(\kappa)^{\frac{n}{2}}\,\kappa^{-n}\,(1-\kappa^2)^{\frac{n}{2}}\,Y^{1-n}
\sim \kappa^{-n}\,(1-\kappa^2)^{\frac{n}{2}}\,Y^{1-n}.
\label{eq:scale_Ohstar}
\end{equation}

Figure~\ref{fig:scaling_verify} verifies all four scaling laws numerically (details in Appendix~\ref{app:algos}). Across orders of magnitude in parameters, the growth-time trifurcation (Figure~\ref{fig:scaling_verify}(a)), the subcritical power-law triggering boundaries for $0 < n < 2$ (Figure~\ref{fig:scaling_verify}(b)), the $\Delta\alpha_{\max} \propto Oh_n^{-2/3}$ law at $n = 2.5$ (Figure~\ref{fig:scaling_verify}(c)), and the crossover collapse at $Oh_n/Oh_n^* = 1$ (Figure~\ref{fig:scaling_verify}(d)) match theory, with fitted power-law slopes deviating by less than $0.3\%$.

\subsection{Amplitude-deficit phase plane and single-parameter master reduction}
During forward subcritical motion ($0 \le \alpha < \alpha_c,\ v = \alpha' > 0$), introducing the amplitude deficit $u(T) \equiv \alpha_c(\kappa, Y) - \alpha(T) \ge 0$ and using $\mu_y = \omega_0^2\alpha_c$ eliminates $Y$ completely:
\begin{equation}
\frac{\mathrm{d}u}{\mathrm{d}T} = -v,
\qquad
\frac{\mathrm{d}v}{\mathrm{d}T} = -\omega_0^2(\kappa)\,u - \mu_v(\kappa, n, Oh_n)\,v^n
\quad\Longrightarrow\quad
\frac{\mathrm{d}u}{\mathrm{d}v} = \frac{v}{\omega_0^2\,u + \mu_v\,v^n}.
\label{eq:du_dv}
\end{equation}
In the first quadrant of the $(u, v)$ plane, all trajectories move monotonically down and to the left, partitioned by a unique separatrix $u = u_{\mathrm{sep}}(v)$ passing through the origin $(0, 0)$. Trajectories above the separatrix strike the vertical axis $u = 0$ and grow unstably; those below strike the horizontal axis $v = 0$ and arrest at a frozen ripple $\alpha_{\mathrm{final}} = \alpha_c - u_{\mathrm{stop}}$. Treating $v$ as the independent variable keeps $\mathrm{d}u/\mathrm{d}v \to 0$ smooth and bounded even along the vertical asymptote for $n > 2$.

The $0/0$ singularity at the origin yields three exact asymptotic startup behaviors:
\begin{equation}
u_{\mathrm{sep}}(v) =
\begin{cases}
\displaystyle \frac{-\mu_v + \sqrt{\mu_v^2 + 4\omega_0^2}}{2\omega_0^2}\,v, & n = 1, \\[10pt]
\displaystyle \frac{v^{2-n}}{(2-n)\,\mu_v} + o(v^{2-n}), & 0 < n < 1, \\[10pt]
\displaystyle \frac{v}{\omega_0} + o(v), & n > 1.
\end{cases}
\label{eq:origin_asymp}
\end{equation}
For $n = 1$, this is an exact closed-form straight line for all $v$. For $n \neq 1$, integrating \eqref{eq:du_dv} once from a small non-singular asymptotic initial condition $(v_\epsilon, u_{\mathrm{sep}}(v_\epsilon))$ up to $v_0$ directly gives $u_{\mathrm{sep}}(v_0)$ without bisection in $Y$ (for $n > 2$, adding the analytical tail $v_{\max}^{2-n}/[(n-2)\mu_v]$ gives $\Delta\alpha_{\max} = u_{\mathrm{sep}}(\infty)$; see Appendix~\ref{app:algos}). The static neutral curve $Y_{\mathrm{static}}$, dynamic boundary $Y_{\mathrm{dyn}}$, and absolute shielding boundary $Y_{\mathrm{shield}}$ follow explicitly:
\begin{align}
Y_{\mathrm{static}} &= \frac{\pi}{4\sqrt{3}}(1-\kappa^2)\,\alpha_0,
\qquad
Y_{\mathrm{dyn}} = \frac{\pi}{4\sqrt{3}}(1-\kappa^2)\bigl[\alpha_0 + u_{\mathrm{sep}}(v_0)\bigr], \notag\\
Y_{\mathrm{shield}} &= \frac{\pi}{4\sqrt{3}}(1-\kappa^2)\bigl[\alpha_0 + \Delta\alpha_{\max}\bigr].
\label{eq:Y_boundaries}
\end{align}

\begin{figure}[htbp]
\centering
\includegraphics[width=0.98\textwidth]{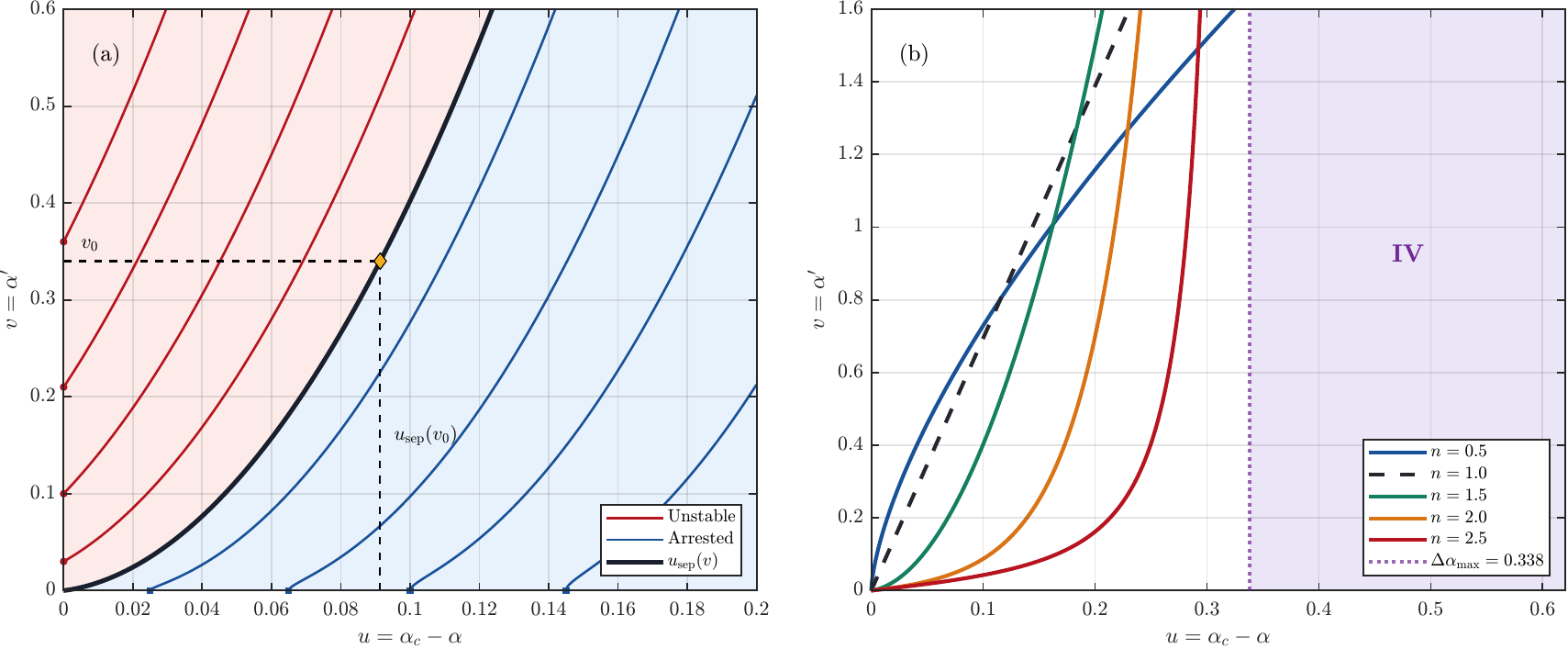}
\caption{Amplitude-deficit phase plane $(u, v)$ of the single-mode HB jet at $\kappa = 0.70$ and $Oh_n = 5.0$: (a) phase trajectories and separatrix $u_{\mathrm{sep}}(v)$ (black solid curve) for $n = 1.5$; the upper-left pink region is the unstable basin (red trajectories follow arrows to $u = 0$), the lower-right blue region is the arrested basin (blue trajectories terminate on $v = 0$), and the diamond marker with dashed projections illustrates direct readout of $u_{\mathrm{sep}}(v_0)$ from $v_0$; (b) separatrices for five values of $n$ (black dashed line for $n = 1.0$, solid curves for other $n$), showing the vertical asymptote $\Delta\alpha_{\max} = 0.338$ (purple dotted line) and absolute dynamic shielding region~IV (purple shading) for $n = 2.5$.}
\label{fig:uv_phase_plane}
\end{figure}

For any $n \neq 1$, introducing the characteristic scales
\begin{equation}
v_* \equiv \left(\frac{\omega_0}{\mu_v}\right)^{\frac{1}{n-1}},
\qquad
u_* \equiv \frac{v_*}{\omega_0} = \omega_0^{-\frac{n-2}{n-1}}\,\mu_v^{-\frac{1}{n-1}},
\end{equation}
and rescaling $u = u_*\hat{u}$, $v = v_*\hat{v}$ reduces \eqref{eq:du_dv} to a single-parameter master equation depending solely on $n$:
\begin{equation}
\frac{\mathrm{d}\hat{u}}{\mathrm{d}\hat{v}} = \frac{\hat{v}}{\hat{u} + \hat{v}^n},
\qquad \hat{u}(0) = 0.
\label{eq:master_ode}
\end{equation}
Denoting the separatrix solution of \eqref{eq:master_ode} by $\hat{u} = U_{\mathrm{master}}(\hat{v}; n)$ and the scaled initial state by $\hat{u}_0 \equiv (\alpha_c - \alpha_0)/u_*$ and $\hat{v}_0 \equiv v_0/v_*$, all parameters $(\kappa, Y, Oh_n, \alpha_0, v_0)$ are absorbed into the scaled coordinates. The stability criterion reduces to $\hat{u}_0 < U_{\mathrm{master}}(\hat{v}_0; n)$ (unstable) versus $\hat{u}_0 \ge U_{\mathrm{master}}(\hat{v}_0; n)$ (arrested), with $\Delta\alpha_{\max} = U_{\mathrm{master}}(\infty; n)\,u_*$. Since $v_*$ is singular as $n \to 1$, \eqref{eq:master_ode} at $n = 1$ corresponds to the normalized line $\frac{\sqrt{5}-1}{2}\hat{v}_0$ ($\mu_v = \omega_0$), while general Bingham parameters use the exact formula in \eqref{eq:origin_asymp}. Figure~\ref{fig:uv_phase_plane} illustrates the $(u, v)$ phase portrait, the direct readout of $u_{\mathrm{sep}}(v_0)$, and the emergence of the vertical shielding asymptote as $n$ crosses $2$.

\subsection{Single-mode stability diagrams and impact-rate rheological inversion}
From \eqref{eq:vel_1m}, the axial-to-radial velocity ratio is $|u_z^{(1)}|/|u_r(R_0)| = 2/\kappa$. To map dynamic stability across $\kappa \in (0, 1)$, we fix the initial axial velocity amplitude $w_0$, setting $v_0(\kappa) = \frac{\kappa}{2}w_0$. The dimensionless initial kinetic energy density is then proportional to $\frac{w_0^2}{4}D(\kappa)$, which corresponds to fixed initial kinetic energy to leading long-wave order (with radial correction $D(\kappa) \in [1, 1.125]$), keeping $Y_{\mathrm{dyn}}(0^+) = \frac{\pi}{4\sqrt{3}}(\alpha_0 + w_0/\sqrt{2})$ finite at $\kappa \to 0^+$ and smoothly approaching zero as $\kappa \to 1^-$. In the statically unstable zone $Y < Y_{\mathrm{static}}$, we define an effective nonlinear growth rate $\sigma_{\mathrm{eff}} \equiv \frac{1}{T_{\mathrm{grow}}}\ln(\alpha_f/\alpha_0)$ from the time $T_{\mathrm{grow}}$ required for a stationary release at $\alpha_0$ to reach a reference amplitude $\alpha_f = 0.5$. Because stationary release excites both growing and decaying linear branches, $\sigma_{\mathrm{eff}}$ reduces to the classical linear growth rate in the large-amplification Newtonian limit ($\alpha_f/\alpha_0 \gg 1$) or creeping limit ($Oh_1 \gg 1$; numerical details in Appendix~\ref{app:algos}). Here $\alpha_f = 0.5$ is a conventional macroscopic reference scale for the reduced ODE; choosing an alternative target (such as $\alpha_f = 0.25$) rescales $\sigma_{\mathrm{eff}}$ quantitatively without changing phase boundaries or the monotonic shift of the most dangerous wavenumber.

\begin{figure}[htbp]
\centering
\includegraphics[width=0.98\textwidth]{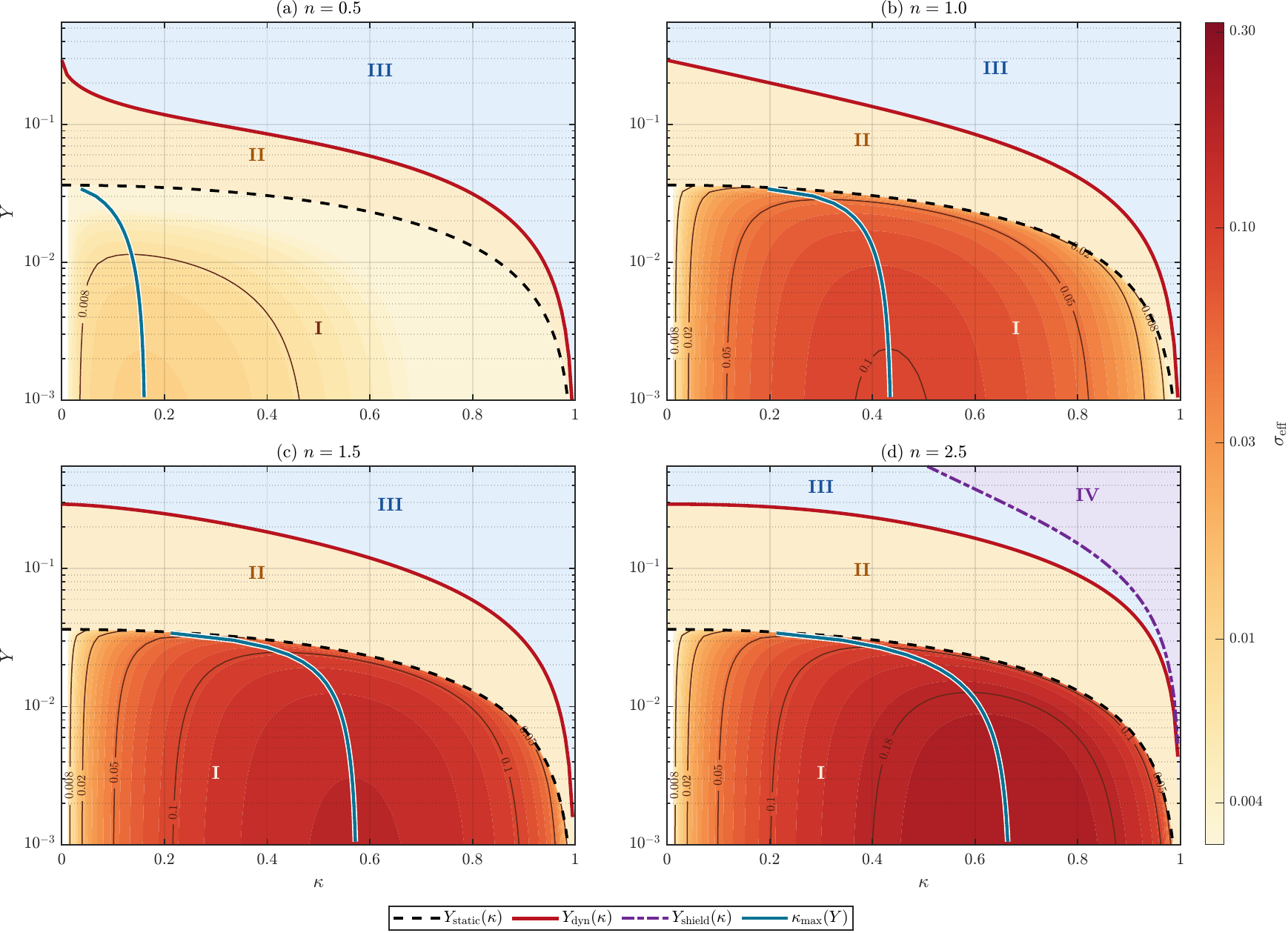}
\caption{Single-mode $(\kappa, Y)$ stability diagrams ($Oh_n = 1.0,\ \alpha_0 = 0.08,\ w_0 = 0.80$): (a) $n = 0.5$, (b) $n = 1.0$, (c) $n = 1.5$, and (d) $n = 2.5$. Black dashed, red solid, and purple dash-dotted curves denote $Y_{\mathrm{static}}(\kappa)$, $Y_{\mathrm{dyn}}(\kappa)$, and $Y_{\mathrm{shield}}(\kappa)$, respectively. Shaded regions denote: I (color map with black isolines), static instability colored by effective growth rate $\sigma_{\mathrm{eff}}$, with the teal curve tracking the most dangerous wavenumber $\kappa_{\max}(Y)$; II (beige), subcritical dynamic triggering; III (blue), dynamic arrest; and IV (purple, panel~d), absolute dynamic shielding for $n > 2$.}
\label{fig:kY_4regimes}
\end{figure}

Figure~\ref{fig:kY_4regimes} compares the $(\kappa, Y)$ stability regimes for $n = 0.5, 1.0, 1.5$, and $2.5$. Below $Y_{\mathrm{static}}$ lies the statically unstable region (I), between $Y_{\mathrm{static}}$ and $Y_{\mathrm{dyn}}$ lies the subcritical dynamic triggering region (II), and above $Y_{\mathrm{dyn}}$ lies the dynamically arrested stable region (III). Increasing $Y$ suppresses short waves and shifts the most dangerous wavenumber $\kappa_{\max}(Y)$ monotonically toward longer wavelengths. Whereas the weakly shear-thickening jet ($n = 1.5$, Figure~\ref{fig:kY_4regimes}(c)) retains only three regimes, the strong shear-thickening jet ($n = 2.5$, Figure~\ref{fig:kY_4regimes}(d)) develops an absolute dynamic shielding region (IV) bounded below by $Y_{\mathrm{shield}}(\kappa)$. From \eqref{eq:scale_shield} and \eqref{eq:Y_boundaries}, this shielding boundary scales asymptotically as $Y_{\mathrm{shield}}(\kappa) \propto \kappa^{-\frac{n}{n-1}} \to \infty$ as $\kappa \to 0^+$ and $Y_{\mathrm{shield}}(\kappa) \propto (1-\kappa^2)^{\frac{n}{2(n-1)}} \to 0$ as $\kappa \to 1^-$. Consequently, absolute dynamic shielding applies at any fixed wavenumber $\kappa > 0$ (or for finite filament lengths imposing a minimum wavenumber $\kappa_{\min}$); on an infinitely long jet, ultra-long-wave perturbations ($\kappa \to 0^+$) generate vanishing strain rates and can still be triggered by sufficiently strong long-wave impacts.

\begin{figure}[htbp]
\centering
\includegraphics[width=0.99\textwidth]{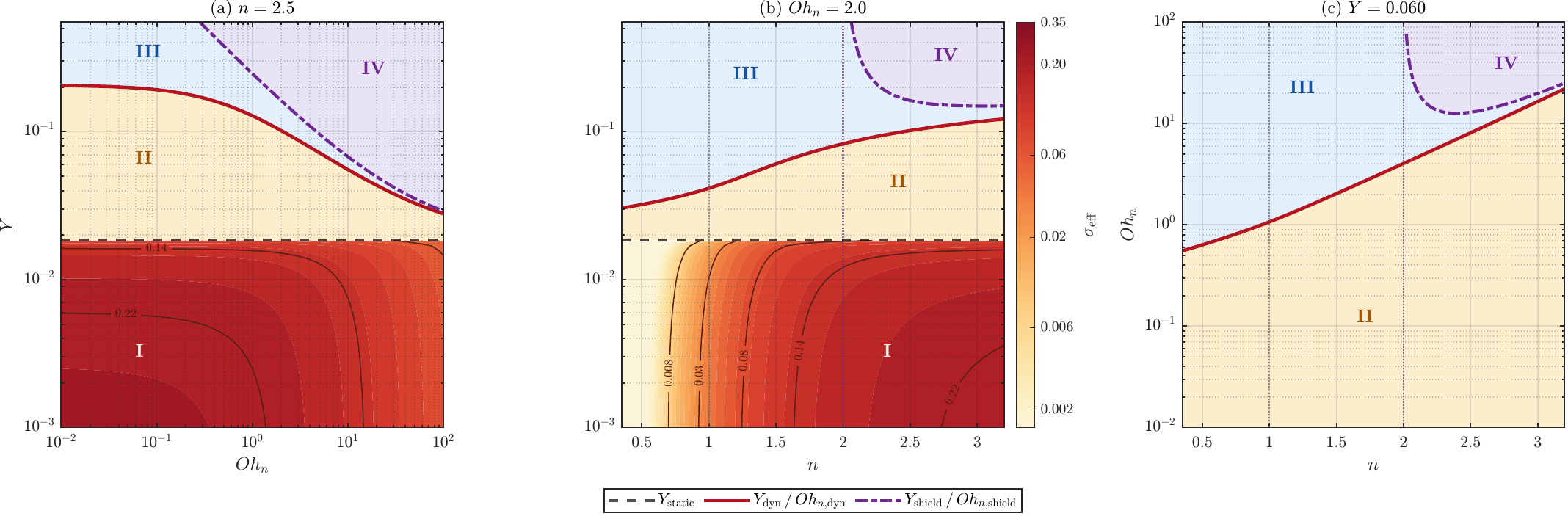}
\caption{Three orthogonal sections of the material parameter space $(n, Oh_n, Y)$ at $\kappa = 0.70$, $\alpha_0 = 0.08$, and $w_0 = 0.80$: (a) $(Oh_n, Y)$ plane at $n = 2.5$; (b) $(n, Y)$ plane at $Oh_n = 2.0$ (sharing the vertical axis and $\sigma_{\mathrm{eff}}$ color scale with panel~a); and (c) $(n, Oh_n)$ plane at $Y = 0.060 > Y_{\mathrm{static}}$ (entirely above static instability, so region I is absent). Black dashed, red solid, and purple dash-dotted curves represent static, dynamic ($Y_{\mathrm{dyn}}$ or $Oh_{n,\mathrm{dyn}}$), and shielding ($Y_{\mathrm{shield}}$ or $Oh_{n,\mathrm{shield}}$) boundaries. Vertical gray and purple dotted lines in (b) and (c) mark $n = 1$ (Bingham plastic) and $n = 2$ (shielding threshold); shaded regions I--IV follow Figure~\ref{fig:kY_4regimes}.}
\label{fig:material_3views}
\end{figure}

\begin{figure}[htbp]
\centering
\includegraphics[width=0.98\textwidth]{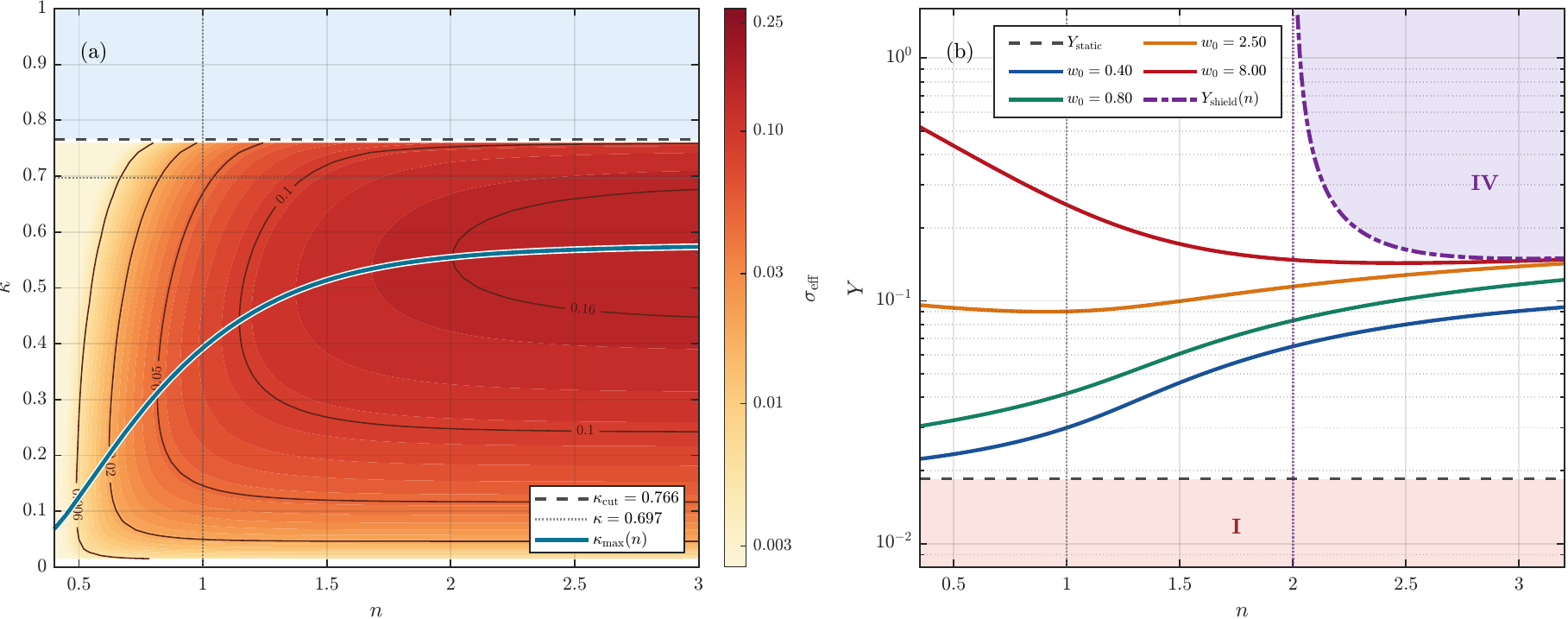}
\caption{Dual role of the power-law index $n$: (a) static dispersion map in the $(n, \kappa)$ plane ($\alpha_0 = 0.08,\ Y = 0.015,\ Oh_n = 1.0$); the blue band above the black dashed cutoff $\kappa_{\mathrm{cut}} = 0.766$ is statically locked, color shading below shows $\sigma_{\mathrm{eff}}$, the teal curve tracks $\kappa_{\max}(n)$, and gray dotted lines mark the inviscid Newtonian value $\kappa = 0.697$ and $n = 1$; (b) impact-rate rheological inversion in the $(n, Y)$ plane for $w_0 = 0.40, 0.80, 2.50, 8.00$ ($\kappa = 0.70,\ \alpha_0 = 0.08,\ Oh_n = 2.0$); the pink bottom band~I below $Y_{\mathrm{static}}$ (black dashed line) is statically unstable, each solid curve in the white region separates dynamic triggering (below) from arrest (above), the purple upper-right region~IV above $Y_{\mathrm{shield}}(n)$ (purple dash-dotted curve) is the shielding zone, and vertical dotted lines mark $n = 1$ and $n = 2$.}
\label{fig:powerlaw_dual}
\end{figure}

Figure~\ref{fig:material_3views} presents three orthogonal sections of the material space $(n, Oh_n, Y)$ at $\kappa = 0.70$. Increasing $Oh_n$ lowers $Y_{\mathrm{dyn}}$ and $Y_{\mathrm{shield}}$, reducing the yield stress required for arrest; in both the $(n, Y)$ and $(n, Oh_n)$ sections, region IV emerges strictly to the right of $n = 2$. Figure~\ref{fig:powerlaw_dual} illustrates the dual effect of $n$: in the static instability zone (Figure~\ref{fig:powerlaw_dual}(a), $\alpha_0 = 0.08,\ Y = 0.015,\ Oh_n = 1.0$), the static cutoff $\kappa_{\mathrm{cut}} = 0.766$ is independent of $n$, whereas $\kappa_{\max}(n)$ rises monotonically from $0.126$ to $0.574$ as $n$ increases from $0.5$ to $3.0$. Under dynamic impact (Figure~\ref{fig:powerlaw_dual}(b)), $Y_{\mathrm{dyn}}(n)$ increases with $n$ at low impact velocity ($w_0 = 0.40$), but reverses completely at high impact velocity ($w_0 = 8.00$), rising steeply on the shear-thinning side ($n < 1$) while remaining bounded below $Y_{\mathrm{shield}}(n)$ for $n > 2$. Scanning $n$ at fixed $Oh_n$ compares a family of fluids having identical apparent viscosity at the intrinsic strain rate $t_c^{-1}$; choosing a different reference strain rate shifts the crossover velocity $w_0$ at which the inversion occurs, without altering the direction of inversion from low to high speeds, and the critical shielding exponent $n = 2$ is independent of both the definition of $Oh_n$ and the matching strain rate.

\section{Two-dimensional multimode variational framework}
\label{sec:multimode_framework}

To remove the single-mode $4/\pi$ plastic upper-bound factor, resolve 2D shear strain rates and internal yield fronts at $\kappa = O(1)$, and analyze multi-wave interactions, we formulate a 2D multimode variational framework coupling axial Fourier modes with a free even-power radial expansion.

\subsection{Free even-power streamfunction and four-component strain rate}
On the co-moving periodic domain $\vartheta = k\tilde{z} \in [0, 2\pi)$ and dimensionless radial coordinate $\xi = r/R_0 \in [0, 1]$, let $\kappa_m = m\kappa$ be the dimensionless wavenumber of mode $m$. A general periodic axisymmetric interface with exact volume-conserving mean radius is written as
\begin{equation}
R(\tilde{z}, t) = \bar{R}(t) + \sum_{m=1}^{M}\Bigl[a_m(t)\cos(m\vartheta) + b_m(t)\sin(m\vartheta)\Bigr],
\qquad
\bar{R}(t) = \sqrt{R_0^2 - \frac{1}{2}\sum_{m=1}^{M}\bigl(a_m^2 + b_m^2\bigr)}.
\label{eq:mm_interface}
\end{equation}
We introduce an axisymmetric Stokes streamfunction ($u_r = -\frac{1}{r}\partial_{\tilde{z}}\psi$, $u_z = \frac{1}{r}\partial_r\psi$) that satisfies incompressibility identically:
\begin{equation}
\psi(\xi, \vartheta, t) = \frac{1}{2}U_0 R_0^2\xi^2
+ R_0^2\sum_{m=1}^{M}\Bigl[f_m^{(c)}(\xi, t)\sin(m\vartheta) - f_m^{(s)}(\xi, t)\cos(m\vartheta)\Bigr].
\label{eq:mm_psi}
\end{equation}
For initial conditions even under $\vartheta \to -\vartheta$, $b_m \equiv 0$ and $f_m^{(s)} \equiv 0$. For two-wave problems with arbitrary phase shift $\Delta\phi \notin \{0^\circ, 180^\circ\}$, the sine branch $f_m^{(s)}$ is retained with identical radial basis structure, boundary condition $f_m^{(s)}(1, t) = -\dot{b}_m/\kappa_m$, and mass matrix; the two branches decouple orthogonally in kinetic and second-order surface energy. Below we drop the superscript $(c)$ and display the cosine-branch formulas.

Regularity and axisymmetry at $\xi = 0$ require each radial function to be an even-power polynomial, $f_m(\xi, t) = \sum_{j=1}^{N} A_{m,j}(t)\xi^{2j}$ ($N \ge 2$; throughout this section primes denote $\partial_\xi$). Enforcing the linearized kinematic condition $f_m(1, t) = -\dot{a}_m/\kappa_m$ and zero tangential shear stress $f_m''(1, t) - f_m'(1, t) + \kappa_m^2 f_m(1, t) = 0$ at $\xi = 1$ eliminates $A_{m,1}$ and $A_{m,2}$, yielding
\begin{equation}
f_m(\xi, t) = \dot{a}_m(t)\,p_m(\xi) + \sum_{j=3}^{N} A_{m,j}(t)\,q_j(\xi),
\label{eq:mm_fm}
\end{equation}
with basis functions
\begin{align}
p_m(\xi) &= -\frac{1}{\kappa_m}\left[\left(1 + \frac{\kappa_m^2}{8}\right)\xi^2 - \frac{\kappa_m^2}{8}\xi^4\right], \notag\\
q_j(\xi) &= \frac{(j+1)(j-2)}{2}\xi^2 - \frac{j(j-1)}{2}\xi^4 + \xi^{2j}\qquad (j = 3,\dots,N).
\label{eq:mm_basis}
\end{align}
Each internal mode satisfies $q_j(1) = 0$ and $q_j''(1) - q_j'(1) = 0$. Consequently, the internal amplitudes $A_{m,3}, \dots, A_{m,N}$ adjust the radial velocity profile without perturbing the normal interfacial velocity or shear-free boundary condition, allowing the variational principle to select the non-Newtonian radial profile automatically.

Differentiating $u_r = -\sum_m \kappa_m \frac{f_m}{\xi}\cos(m\vartheta)$ and $u_z = U_0 + \sum_m \frac{f_m'}{\xi}\sin(m\vartheta)$ yields a four-component strain-rate field that is pointwise traceless ($\dot{\gamma}_{rr} + \dot{\gamma}_{\theta\theta} + \dot{\gamma}_{zz} \equiv 0$), regular on the axis, and shear-free at $\xi = 1$:
\begin{align}
\dot{\gamma}_{zz} &= \frac{2}{R_0}\sum_{m=1}^{M}\kappa_m\frac{f_m'}{\xi}\cos(m\vartheta),
& \dot{\gamma}_{\theta\theta} &= -\frac{2}{R_0}\sum_{m=1}^{M}\kappa_m\frac{f_m}{\xi^2}\cos(m\vartheta), \notag\\
\dot{\gamma}_{rr} &= -\frac{2}{R_0}\sum_{m=1}^{M}\kappa_m\frac{\xi f_m' - f_m}{\xi^2}\cos(m\vartheta),
& \dot{\gamma}_{rz} &= \frac{1}{R_0}\sum_{m=1}^{M}\frac{\xi f_m'' - f_m' + \kappa_m^2\xi f_m}{\xi^2}\sin(m\vartheta),
\label{eq:mm_strain}
\end{align}
with second invariant $\dot{\gamma} = \sqrt{\frac{1}{2}(\dot{\gamma}_{rr}^2 + \dot{\gamma}_{\theta\theta}^2 + \dot{\gamma}_{zz}^2) + \dot{\gamma}_{rz}^2}$.

\subsection{Duvaut--Lions variational inequality and dimensionless discrete system}
We collect the $(N-1)$ generalized velocities and radial basis functions of mode $m$ as
\begin{equation}
\bm{v}_m(t) \equiv \bigl(\dot{a}_m,\,A_{m,3},\,\dots,\,A_{m,N}\bigr)^{\mathrm{T}},
\qquad
\bigl(\varphi_{m,1},\,\dots,\,\varphi_{m,N-1}\bigr) \equiv \bigl(p_m,\,q_3,\,\dots,\,q_N\bigr).
\end{equation}
To $O(\alpha^2)$ on the fixed cylindrical domain, trigonometric orthogonality decouples both kinetic energy and quadratic surface energy across axial modes:
\begin{equation}
\Delta E_k = \frac{1}{2}\sum_{m=1}^{M}\bm{v}_m^{\mathrm{T}}\bm{M}_m\bm{v}_m,
\qquad
\Delta E_s^{(2)} = \sum_{m=1}^{M}\frac{\pi\gamma L}{2 R_0}(\kappa_m^2 - 1)\,a_m^2,
\label{eq:mm_Ek_Es}
\end{equation}
where the constant symmetric positive-definite mass matrix $\bm{M}_m$ has entries
\begin{equation}
M_{m,rs} = \pi\rho R_0^2 L\int_0^1\left[\kappa_m^2\frac{\varphi_{m,r}\varphi_{m,s}}{\xi} + \frac{\varphi_{m,r}'\varphi_{m,s}'}{\xi}\right]\mathrm{d}\xi.
\label{eq:mm_M_entry}
\end{equation}
(Explicit $N = 3$ expressions and kinetic-energy orthogonalization for large $N$ are given in Appendix~\ref{app:algos}.) All modal coupling enters solely through the total HB dissipation potential $\mathcal{D}(\bm{v}) = 2\pi\int_0^L\int_0^{R_0}\bigl(\tau_y\dot{\gamma} + \frac{K}{n+1}\dot{\gamma}^{n+1}\bigr)r\,\mathrm{d}r\,\mathrm{d}\tilde{z} = \mathcal{D}_y + \mathcal{D}_v$. Galerkin projection of the \citet{Duvaut1976} variational inequality onto the $M(N-1)$-dimensional conforming velocity space yields the unregularized multimode variational inequality
\begin{equation}
\begin{aligned}
\sum_{m=1}^{M}\bm{M}_m\dot{\bm{v}}_m\cdot(\bm{w}_m - \bm{v}_m)
&+ \sum_{m=1}^{M}\frac{\pi\gamma L}{R_0}(\kappa_m^2 - 1)\,a_m\bigl(w_{m,1} - \dot{a}_m\bigr) \\
&+ \mathcal{D}(\bm{w}) - \mathcal{D}(\bm{v}) \ge 0,
\qquad \forall\,\bm{w} \in \mathbb{R}^{M(N-1)}.
\end{aligned}
\label{eq:mm_vi}
\end{equation}
Choosing $\bm{w}_m = (1 \pm \epsilon)\bm{v}_m$ ($\epsilon \to 0^+$) yields the exact energy dissipation identity $\frac{\mathrm{d}}{\mathrm{d}t}(\Delta E_k + \Delta E_s^{(2)}) = -W_y - W_v \le 0$. Substituting the arrested state $\bm{v}_m = \dot{\bm{v}}_m = \bm{0}$ and setting $\bm{w}_m = \lambda\hat{\bm{w}}_m$ ($\lambda \to 0^+$) eliminates the $O(\lambda^{n+1})$ viscous term, giving the regularization-free necessary and sufficient static locking condition
\begin{equation}
\sum_{m=1}^{M}\frac{\pi\gamma L}{R_0}(1 - \kappa_m^2)\,a_m\,\hat{w}_{m,1} \le \mathcal{D}_y(\hat{\bm{w}}),
\qquad \forall\,\hat{\bm{w}} \in \mathbb{R}^{M(N-1)}.
\label{eq:mm_static_lock}
\end{equation}
In keeping with viscoplastic limit analysis and non-smooth convex optimization \citep{Frigaard2005,Glowinski2011,Bleyer2015,Chaparian2017,Saramito2017}, minimizing the convex functional $\mathcal{D}_y(\hat{\bm{w}})$ subject to unit capillary release power via iteratively reweighted least squares (IRLS) yields the static yield threshold and 2D yield surface directly. By subspace nesting, the threshold is monotonically non-increasing in $(M, N)$; combined with the uniform lower bound $\sqrt{3}$ proved in Appendix~\ref{app:mm_proofs}, it converges monotonically to a finite limit as $(M, N) \to \infty$.

Using the scales $R_0$, $t_c$, and $u_c = R_0/t_c$ from Section~\ref{sec:single_mode}, we define $\alpha_m = a_m/R_0$, $\bm{V}_m = \bm{v}_m/u_c$, $\widetilde{\bm{M}}_m = \bm{M}_m/(\pi\rho R_0^2 L)$, and $\widetilde{\mathcal{D}}(\bm{V}) = \frac{1}{2\pi}\int_0^{2\pi}\int_0^1\bigl(Y\tilde{\dot{\gamma}} + \frac{Oh_n}{n+1}\tilde{\dot{\gamma}}^{n+1}\bigr)2\xi\,\mathrm{d}\xi\,\mathrm{d}\vartheta$. For dynamic integration, we adopt the strictly convex Bercovier--Engelman regularized potential \citep{Bercovier1980}:
\begin{equation}
\widetilde{\mathcal{D}}_\varepsilon(\bm{V}) = \frac{1}{2\pi}\int_0^{2\pi}\int_0^1\left[Y\sqrt{\tilde{\dot{\gamma}}^2 + \varepsilon^2} + \frac{Oh_n}{n+1}\bigl(\tilde{\dot{\gamma}}^2 + \varepsilon^2\bigr)^{\frac{n+1}{2}}\right]2\xi\,\mathrm{d}\xi\,\mathrm{d}\vartheta.
\label{eq:reg_potential}
\end{equation}
(The viscous term is smoothed identically to remove the derivative singularity at $\tilde{\dot{\gamma}} = 0$ for $0 < n < 1$, and convergence is verified by reducing $\varepsilon$; for alternative regularizations see \citealp{Papanastasiou1987}.) Equation~\eqref{eq:mm_vi} then becomes a closed $MN$-dimensional first-order ODE system:
\begin{equation}
\frac{\mathrm{d}\alpha_m}{\mathrm{d}T} = V_{m,1},
\qquad
\widetilde{\bm{M}}_m\frac{\mathrm{d}\bm{V}_m}{\mathrm{d}T} + (\kappa_m^2 - 1)\,\alpha_m\,\bm{e}_1 = -\nabla_{\bm{V}_m}\widetilde{\mathcal{D}}_\varepsilon(\bm{V}_1, \dots, \bm{V}_M),
\qquad m = 1, \dots, M,
\label{eq:mm_ode}
\end{equation}
where $\bm{e}_1 = (1, 0, \dots, 0)^{\mathrm{T}}$. Setting $M = 1$ and $N = 2$, dropping the $O(\kappa^2)$ $\xi^4$ correction in $p_1(\xi)$ (along with $\dot{\gamma}_{rz}$), and taking $\varepsilon \to 0$ recovers every coefficient of the single-mode equation~\eqref{eq:ode_nd}; in the Newtonian creeping limit, increasing $N$ converges to the exact 3D solution of \citet{Rayleigh1892}.

Two distinct small parameters should be separated here. The multimode expansion using a free even-power radial basis does not require slenderness ($\kappa \ll 1$) and applies across the full unstable band $0 < \kappa < 1$ provided $(M, N)$ are adequately resolved. Rather, the model relies on small-amplitude and small-slope approximations ($\alpha_1 \ll 1$, $|R_{\tilde{z}}| \ll 1$, and $\kappa_m\alpha_1 \ll 1$ for high-wavenumber surface modes), which justify quadratic truncation of surface energy and evaluation of boundary conditions on the fixed cylinder $r = R_0$. The quantitative range of validity of these approximations is calibrated against a body-fitted variable-boundary solver in Section~\ref{subsec:bf_calib}.

\subsection{Truncation criterion and static convergence estimate}
\label{subsec:mm_trunc}
To guide the choice of axial truncation $M$ in Section~\ref{sec:results} and bound finite-truncation errors, the energy dissipation identity and an extremal non-negative trigonometric polynomial construction due to \citet{Fejer1916} yield two analytical estimates (proofs in Appendix~\ref{app:mm_proofs}).

First, let $m_{\mathrm{u}} \equiv \lfloor 1/\kappa \rfloor$ denote the number of non-stabilizing (unstable or neutral) modes in one wavelength. Provided these finitely many low modes remain bounded on $[0, T]$ and the cutoff $K$ satisfies $(K+1)\kappa > 1$ ($K \ge m_{\mathrm{u}}$), then for every $N \ge 2$ and every total truncation $M > K$ (including $M \to \infty$), the tail contribution of modes $m > K$ to the volume correction $\sum a_m^2$ satisfies a uniform bound independent of $(M, N)$:
\begin{equation}
\sum_{m = K+1}^{M} a_m(t)^2
\le \frac{2 R_0 M_0}{\pi\gamma L\bigl[(K+1)^2\kappa^2 - 1\bigr]} = O\!\left(\frac{1}{K^2}\right),
\label{eq:vol_bound_main}
\end{equation}
where the non-negative constant $M_0$ depends only on the initial total energy and the amplitude bound of the $m_{\mathrm{u}}$ non-stabilizing modes. Equation~\eqref{eq:vol_bound_main} prevents divergence of the volume correction as $M \to \infty$ and gives the dynamic truncation criterion $M \gg m_{\mathrm{u}} = \lfloor 1/\kappa \rfloor$: at $\kappa = 0.70$ only $m_{\mathrm{u}} = 1$ unstable mode exists and moderate $M$ suffices, whereas at $\kappa_1 = 0.25$ ($m_{\mathrm{u}} = 4$, comprising three linearly unstable modes and one neutral mode) a larger truncation is required.

Second, in the slender limit, the $M$-mode static threshold $\alpha_{c,M} = C_y^{(M)}\frac{Y}{1-\kappa^2}$ for a single-mode perturbation satisfies the $\kappa$-independent two-sided bound
\begin{equation}
\sqrt{3} \;<\; C_y^{(M)} \;\le\; \frac{\sqrt{3}}{\cos\!\left(\dfrac{\pi}{M+2}\right)}
= \sqrt{3}\left[1 + \frac{\pi^2}{2(M+2)^2} + O(M^{-4})\right].
\label{eq:mm_sandwich}
\end{equation}
Equation~\eqref{eq:mm_sandwich} establishes analytically that the multimode threshold converges from the single-mode bound $4\sqrt{3}/\pi$ to the slender limit $\sqrt{3}$ of \citet{Balmforth2010a} at rate $O(M^{-2})$, and quantifies the unavoidable finite-$M$ relative threshold margin $\sim \frac{\pi^2}{2M^2}$ that sets the lower cutoff for observing near-threshold localization in Section~\ref{subsec:mm_laws}.

\section{Multimode mechanisms and finite-amplitude body-fitted calibration}
\label{sec:results}

Based on \eqref{eq:mm_static_lock} and \eqref{eq:mm_ode}, static locking thresholds are solved via annealed iteratively reweighted least squares (IRLS) convex optimization, and dynamic trajectories are integrated with the implicit stiff solver \texttt{ode15s} using exact analytical Jacobians (operator accuracy, grid convergence, and energy-conservation checks are documented in Appendix~\ref{app:algos}). Below we examine the non-slender 2D static threshold and localized onset scaling, 2D yield-front morphology, multimode persistence of dynamic shielding, two-wave beating interference, and finite-amplitude error calibration via a body-fitted variable-boundary model.

\subsection{Non-slender static boundary, odd-harmonic cascade, and near-threshold \texorpdfstring{$+1/2$}{+1/2} scaling shift}
\label{subsec:mm_laws}
For a single-mode initial perturbation (and for the odd-integer two-wave combinations of Section~\ref{subsec:mm_beating}), the interfacial displacement satisfies half-period anti-symmetry $\eta(\vartheta + \pi) = -\eta(\vartheta)$, so the capillary work released by any even mode vanishes identically. For any trial vector $\bm{w} = \bm{w}_{\mathrm{odd}} + \bm{w}_{\mathrm{even}}$ containing even modes, define its half-period anti-symmetric reflection $\tilde{\bm{w}} \equiv \bm{w}_{\mathrm{odd}} - \bm{w}_{\mathrm{even}}$ (corresponding in the co-moving frame to the perturbation velocity field $-\bm{u}_{\bm{w}}(\xi, \vartheta + \pi)$). By convexity of $\mathcal{D}_y$ and its invariance under half-period shift and sign reversal ($\mathcal{D}_y(\tilde{\bm{w}}) = \mathcal{D}_y(\bm{w})$), we obtain $\mathcal{D}_y(\bm{w}_{\mathrm{odd}}) = \mathcal{D}_y\bigl(\frac{\bm{w}+\tilde{\bm{w}}}{2}\bigr) \le \mathcal{D}_y(\bm{w})$. Consequently, a global static minimizer exists with vanishing even modes, so restricting to the pure odd-mode subspace yields the same static threshold as the full even--odd space. In the fixed-domain $O(\alpha^2)$ dynamic system \eqref{eq:mm_ode}, the pure odd-mode subspace is also a strictly invariant manifold for half-period anti-symmetric initial data: under pure odd modes, the velocity and strain-rate tensor are $\pi$-anti-periodic ($\dot{\bm{\gamma}}(\xi, \vartheta+\pi) = -\dot{\bm{\gamma}}(\xi, \vartheta)$), making the scalar invariant $\dot{\gamma}$ $\pi$-periodic and the deviatoric stress $\bm{\tau}$ $\pi$-anti-periodic; its inner product with $\pi$-periodic even-mode basis tensors over $[0, 2\pi)$ therefore vanishes identically, maintaining $\alpha_{2k} \equiv 0$ and $\bm{V}_{2k} \equiv \bm{0}$.

\begin{figure}[htbp]
\centering
\includegraphics[width=0.99\textwidth]{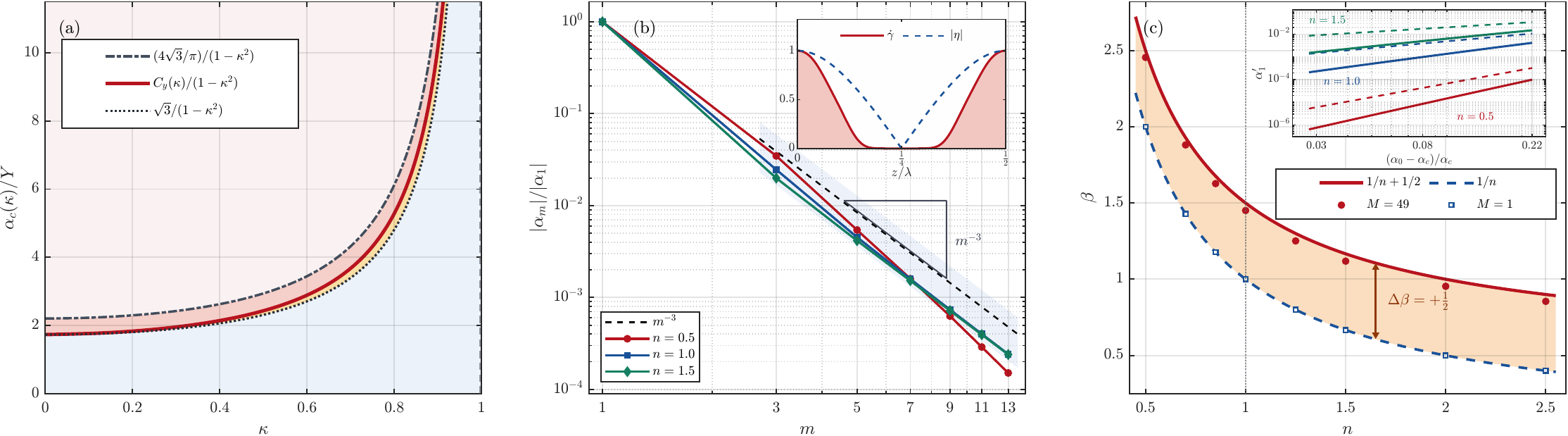}
\caption{Single-wave multimode results in the 2D framework. (a) Non-slender static critical amplitude $\alpha_c(\kappa)/Y = C_y(\kappa)/(1-\kappa^2)$ (red solid curve, $M = 25$, $N = 6$) compared with the single-mode upper bound (gray dash-dotted curve) and slender lower bound (black dotted curve): the lower-right blue region is statically locked, the narrow yellow band between the slender bound and red curve is the non-slender 2D shear stabilization increment, the pink band between the red curve and single-mode bound is the stability overestimation from neglecting localized yielding, and the upper gray region is unstable in both models. (b) Odd-harmonic amplitude spectrum during near-threshold onset ($\kappa = 0.70$, $Y = 0.020$, $Oh_n = 1.0$, $\varepsilon = 10^{-5}$, $M = 13$, $N = 4$); the black dashed line, slope triangle, and shaded band mark the $m^{-3}$ scaling, and the inset contrasts the smooth half-period interface $|\eta|$ (blue dashed) with the localized hinge strain rate $\dot{\gamma}$ (red solid with pink fill, $M = 15$, $N = 4$, showing a rigid node at $z/\lambda = 1/4$). (c) Shift $\Delta\beta = +1/2$ of the near-threshold onset-rate exponent over $n \in [0.50, 2.50]$ ($\kappa = 0.30$, $Oh_n = 0.30$, $Y = 0.040$; red circles and solid line for slender basis $M = 49$, blue squares and dashed line for $M = 1$, shaded orange band and arrows indicating the $+1/2$ shift, vertical dotted line at $n = 1$); the inset shows the underlying log--log fits (solid $M = 49$, dashed $M = 1$).}
\label{fig:mm_laws}
\end{figure}

Figure~\ref{fig:mm_laws} summarizes three quantitative multimode results for a single-wave initial perturbation. In Figure~\ref{fig:mm_laws}(a) ($M = 25$, $N = 6$), the 2D static threshold coefficient $C_y(\kappa)$ rises monotonically from $1.744$ at $\kappa = 0.08$ to $1.955$ at $\kappa = 0.98$, while the static critical amplitude $\alpha_c(\kappa)/Y = C_y(\kappa)/(1-\kappa^2)$ diverges at the Rayleigh--Plateau cutoff $\kappa \to 1^-$. Across the entire unstable band, $C_y(\kappa)$ lies between the slender limit $\sqrt{3} \approx 1.732$ of \citet{Balmforth2010a} and the single-mode global upper bound $4\sqrt{3}/\pi \approx 2.205$. At long wavelengths, permitting rigid plugs near the nodes drives the multimode threshold toward $\sqrt{3}$ in accordance with \eqref{eq:mm_sandwich}; the region between the single-mode bound and the 2D curve represents the stability overestimation incurred when single-mode theory excludes localized yielding. At short wavelengths, 2D shear dissipation induced by radial flow raises the threshold above $\sqrt{3}$, producing the non-slender stabilization band between the 2D curve and the slender lower bound.

Once a single-wave perturbation slightly exceeds the static threshold, deformation localizes into narrow plastic hinges centered on the crest and trough, while the nodal segments translate as nearly rigid plugs (inset of Figure~\ref{fig:mm_laws}(b), $M = 15$, $N = 4$). In spectral space, this localization spontaneously excites a cascade of odd harmonics ($m = 3, 5, \dots, 13$). At $\kappa = 0.70$, only $m_{\mathrm{u}} = 1$ non-stabilizing mode exists, so taking $M = 13$, $N = 4$ ($7$ odd modes) satisfies the truncation criterion \eqref{eq:vol_bound_main} and covers the capillary-stabilizing range. At $Y = 0.020$, $Oh_n = 1.0$, and $\varepsilon = 10^{-5}$, starting from rest with fundamental perturbations $\alpha_1(0) = 0.115$ ($n = 0.5$) and $0.105$ ($n = 1.0, 1.5$) and evolving to $\alpha_1 = 0.18$ yields harmonic spectra decaying faster than the $m^{-3}$ reference scaling: fitted power-law slopes over $m = 3\text{--}13$ are $-3.70$, $-3.14$, and $-3.01$ for $n = 0.5$, $1.0$, and $1.5$, respectively, with terminal amplitude ratios $|\alpha_{13}|/|\alpha_1|$ of only $1.5\text{--}2.4\times 10^{-4}$. Because the strain rate near a yield boundary scales as $\dot{\gamma} \propto (\vartheta_y - \vartheta)_+^{1/n}$, decreasing $n$ increases the regularity order $1/n$ and steepens spectral decay, leaving the perturbation energy concentrated in the fundamental mode.

Near-threshold onset velocity is likewise controlled by localized yielding. When the excess amplitude falls inside the intermediate localization window $\frac{\pi^2}{2M^2} \ll \frac{\alpha_0 - \alpha_c}{\alpha_c} \ll 1$, the axial width of each yielded hinge shrinks as $(\alpha_0 - \alpha_c)^{1/2}$, shifting the scaling exponent of the fundamental onset rate $\alpha_1' \propto \bigl[(\alpha_0 - \alpha_c)/\alpha_c\bigr]^\beta$ from the single-mode value $\beta = 1/n$ to $\beta = 1/n + 1/2$. The lower bound $\frac{\pi^2}{2M^2}$ of this window is set directly by the finite-truncation margin in \eqref{eq:mm_sandwich}. Because 2D radial shear corrections are negligible at $\kappa = 0.30$, Figure~\ref{fig:mm_laws}(c) employs the slender radial basis with quasi-steady damped Newton iteration up to $M = 49$, depressing the truncation cutoff to about $2\times 10^{-3}$ to open a clean power-law window across eight flow-behavior indices $n \in [0.50, 2.50]$ at $Oh_n = 0.30$ and $Y = 0.040$. The measured exponent shift remains $\Delta\beta = +0.451\text{--}+0.455$ across all $n$ (the slight shortfall from the ideal $+0.500$ reflects finite window width), confirming that the $+1/2$ increment arises purely from geometric contraction of the yielded zone and is independent of the rheological index. Because high-order capillary stabilization keeps the interface globally smooth, near-threshold localized growth obeys the modified power law $\mathrm{d}s/\mathrm{d}T \propto s^{1/n + 1/2}$. Integrating over the localized onset window shifts the logarithmic divergence boundary of the near-threshold viscoplastic growth time from $1/n = 1$ ($n = 1$) in the single-mode model to $\frac{1}{n} + \frac{1}{2} = 1$ ($n = 2$): under localized yielding, the incubation time of a Bingham fluid ($n = 1$) diverges algebraically as $(\Delta\alpha)^{-1/2}$, $n = 2$ exhibits logarithmic divergence, and only for $n > 2$ does the viscoplastic onset time remain finite as $\Delta\alpha \to 0^+$ (with inertia still adding a weak logarithmic startup delay at vanishingly small excess amplitude), matching the critical exponent of subcritical dynamic shielding.

\subsection{Wavenumber evolution of the 2D hourglass yield front}
\begin{figure}[htbp]
\centering
\includegraphics[width=0.98\textwidth]{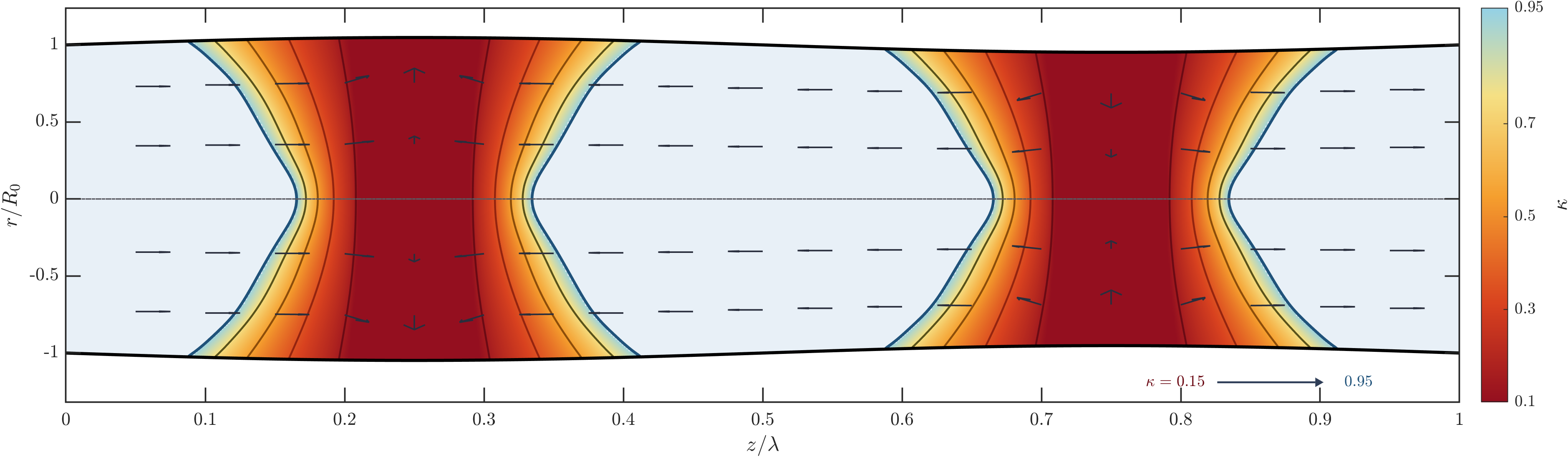}
\caption{Evolution of the 2D yield front in a symmetric small-slope free jet over one wavelength, shifted axially by $\lambda/4$ relative to $\cos\vartheta$ for clarity ($\alpha_{\mathrm{vis}} = 0.048$, $M = 25$, $N = 6$, yield boundary at $\dot{\gamma}/\dot{\gamma}_{\max} = 0.05$). Outer black solid lines mark the free surface and the horizontal dash-dotted line $r/R_0 = 0$ is the symmetry axis. Gray zones around the nodes ($z/\lambda = 0, 0.5, 1$) remain unyielded rigid plug cores at all wavenumbers. Inside the crest compression hinge ($z/\lambda = 0.25$) and trough extension hinge ($z/\lambda = 0.75$), the red-to-blue shading indicates the onset wavenumber $\kappa$ at which each point enters the yielded zone (colorbar at right: red yields at long wavelengths, while outer yellow and blue layers join as $\kappa$ grows). Five nested contours correspond to $\kappa = 0.15, 0.35, 0.55, 0.75, 0.95$; bottom arrows show front expansion with increasing $\kappa$, and black vectors show a representative flow field ($\kappa = 0.60$).}
\label{fig:mm_yield_2d}
\end{figure}

Figure~\ref{fig:mm_yield_2d} maps the internal 2D yield geometry across one full wavelength of a symmetric small-slope longitudinal section ($\alpha_{\mathrm{vis}} = 0.048$, $M = 25$, $N = 6$), defining the yield front by the normalized strain-rate contour $\dot{\gamma}/\dot{\gamma}_{\max} = 0.05$ (because the final IRLS smoothing parameter is reduced to $\varepsilon_{\mathrm{IRLS}} = 5\times 10^{-6}$, the strain-rate transition across the yield surface is steep and contour positions are insensitive to small threshold variations). The continuous red-to-blue shading denotes the onset wavenumber $\kappa$ at which each spatial point first enters the yielded domain, overlaid with five representative contours ($\kappa = 0.15, 0.35, 0.55, 0.75, 0.95$). At every wavenumber, plastic deformation stays concentrated within the crest compression hinge and trough extension hinge, while rigid translating plug cores persist around the nodes.

In the long-wave limit ($\kappa = 0.08$), the ratio of peak internal shear rate to peak total strain rate is only $0.008$, the yield fronts are nearly vertical planes normal to the axis, and the unyielded rigid plug occupies a volume fraction of $0.83$. As $\kappa$ increases to $0.98$, radial flow drives the peak shear-rate ratio up to $0.183$ and contracts the rigid-core volume fraction to $0.48$. Enhanced shear and radial gradients near the free surface flare the yield fronts outward toward $r = R_0$ into an hourglass shape; at $\kappa = 0.98$, the yielded axial half-width along the free surface reaches $1.93$ times its value on the centerline. Expansion of the yielded volume together with additional 2D shear dissipation accounts directly for the monotonic rise of $C_y(\kappa)$ with wavenumber in Figure~\ref{fig:mm_laws}(a).

\subsection{Multimode verification of \texorpdfstring{$n > 2$}{n>2} dynamic shielding and rheological inversion}
\begin{figure}[htbp]
\centering
\includegraphics[width=0.99\textwidth]{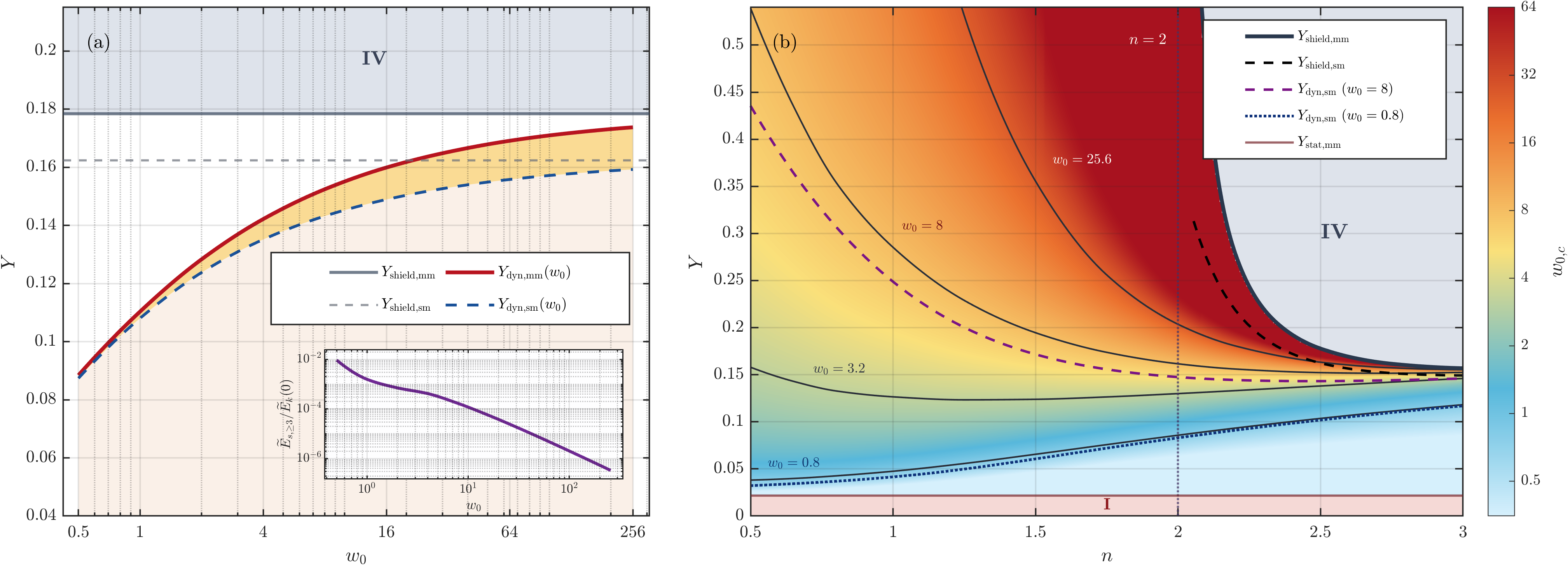}
\caption{Multimode verification of $n > 2$ dynamic shielding and rheological inversion ($\kappa = 0.70$, $Oh_n = 2.0$, $\alpha_0 = 0.08$, $\varepsilon = 10^{-5}$). (a) Multimode triggering boundary $Y_{\mathrm{dyn,mm}}(w_0)$ (red solid curve, $M = 9$, $N = 4$) and single-mode analytical boundary $Y_{\mathrm{dyn,sm}}(w_0)$ (blue dashed curve) at $n = 2.5$ across a $512$-fold scan in $w_0$. The bottom pink region triggers in both models; the yellow wedge between the red solid and blue dashed curves marks the extra triggering margin from multimode localization; the narrow white band between the red curve and the multimode barrier $Y_{\mathrm{shield,mm}} = 0.178$ (dark gray solid line; cf.\ single-mode barrier $Y_{\mathrm{shield,sm}} = 0.162$, gray dashed line) is arrested at finite $w_0$ but triggerable at higher impact speed; the upper blue-gray region~IV is the absolute shielding zone. The inset shows the peak higher-mode energy ratio $\widetilde{E}_{s,\ge 3}/\widetilde{E}_k(0)$ at $Y = 0.22$ dropping to $3.36\times 10^{-7}$. (b) Continuous critical impact-velocity diagram in $(n, Y, w_{0,c})$ from $12\times 8$ multimode bisection scans ($M = 7$, $N = 3$): lower pink region~I below the brown solid line $Y_{\mathrm{stat,mm}}$ is statically unstable; the central blue-to-red map and black contours show $\log_{10} w_{0,c}$ (logarithmic colorbar at right), with blue dotted and purple dashed curves giving single-mode references and the vertical dotted line marking $n = 2$; upper-right blue-gray region~IV above the dark-blue solid curve $Y_{\mathrm{shield,mm}}$ (black dashed curve: single-mode $Y_{\mathrm{shield,sm}}$) is the multimode shielding zone.}
\label{fig:mm_shielding}
\end{figure}

Single-mode theory predicts an absolute dynamic shielding barrier for strongly shear-thickening jets ($n > 2$). To test whether energy redistribution into freely evolving higher axial and radial modes undermines this barrier under high-speed impact, Figure~\ref{fig:mm_shielding}(a) scans the initial axial velocity $w_0$ across a $512$-fold range up to $w_0 = 256$ at $\kappa = 0.70$, $Oh_n = 2.0$, $\alpha_0 = 0.08$, $n = 2.5$, and $\varepsilon = 10^{-5}$ using $M = 9$, $N = 4$ ($5$ odd modes, a $20$-dimensional first-order ODE system). The multimode dynamic triggering threshold $Y_{\mathrm{dyn,mm}}(w_0)$ again approaches a finite asymptote: as $w_0$ rises from $64$ to $128$ and $256$, $Y_{\mathrm{dyn,mm}}$ progresses through $0.1691$, $0.1718$, and $0.1737$. Extrapolating with the $w_0^{2-n}$ tail yields a multimode shielding barrier $Y_{\mathrm{shield,mm}} = 0.1784$, slightly above the single-mode analytical value $0.1623$. The lower-right inset tracks the peak ratio of higher-mode surface energy to initial kinetic energy, $\max(\widetilde{E}_{s,\ge 3}/\widetilde{E}_k(0))$, which drops to $3.36\times 10^{-7}$ at $w_0 = 256$. In the strongly shear-thickening regime, short-wavelength modes carry higher local strain rates and therefore incur stronger power-law damping; they cannot open a low-resistance energy-escape channel and decay rapidly. Scanning up to $w_0 = 256$ tests the asymptotic saturation of the ideal HB equations numerically. In exact free-surface mechanics, by the Reynolds transport theorem, nonlinear advection drops out of the global mechanical energy balance (merely redistributing kinetic energy across modes and elevating local strain rates), and moving-boundary geometry modifies the $O(w_0^2)$ leading kinetic energy only at $O(\alpha)$, whereas power-law dissipation per unit displacement grows as $O(Oh_n w_0^n)$ for $n > 2$ and still dominates all quadratic kinetic terms at high speed. The qualitative existence of shielding is therefore unaffected by the fixed-domain small-amplitude approximation; its physical interpretation for real finite-window shear-thickening suspensions is discussed in Section~\ref{sec:conclusions}.

To verify low-to-high-speed rheological inversion across the continuous parameter plane, Figure~\ref{fig:mm_shielding}(b) maps the critical impact velocity $\log_{10} w_{0,c}(n, Y)$ over $n \in [0.5, 3.0]$ and $w_0 \in [0.35, 64]$ via $12\times 8$ warm-started bisection scans at $M = 7$, $N = 3$ ($4$ odd modes, $12$-dimensional system, deviating from $M = 9$, $N = 4$ by less than $0.5\%$; triggering and arrest criteria are detailed in Appendix~\ref{app:algos}). Iso-velocity contours tilt slightly upward toward larger $n$ at low speed ($w_0 = 0.8$), cross a transition near $w_0 \approx 3.2$, and reverse slope at high speed ($w_0 = 8, 25.6$) to climb steeply on the shear-thinning side; above the $n > 2$ multimode barrier, the jet enters the impenetrable shielding zone ($Y_{\mathrm{shield,mm}} = 0.1568$ at $n = 3.0$, close to the single-mode analytical value $0.1493$). Both rheological inversion and $n > 2$ dynamic shielding established in Section~\ref{sec:single_mode} therefore survive full multimode coupling. At $\kappa = 0.70$, the ratio of multimode to single-mode static critical plastocapillary number is $Y_{\mathrm{stat,mm}}/Y_{\mathrm{static}} = 1.168$ for the $M = 7$, $N = 3$ truncation of Figure~\ref{fig:mm_shielding}(b) (converging to $1.176$ at $M = 15\text{--}25$, $N = 6$); under strong impact the yielded hinge widens axially toward full-domain yielding, narrowing the multimode-to-single-mode barrier ratio further to $1.10$ ($n = 2.5$) and $1.05$ ($n = 3.0$). The quantitative domain of validity of the fixed-domain system should be noted: a volume-conserving monochromatic jet pinches off geometrically when its trough radius $R_{\min} = R_0\bigl(\sqrt{1-\alpha^2/2} - \alpha\bigr)$ vanishes at $\alpha_{\mathrm{pinch}} = \sqrt{2/3} \approx 0.817$, and Section~\ref{subsec:bf_calib} establishes quantitative accuracy of the fixed-domain formulation for $\alpha_1 \le 0.10\text{--}0.20$. The low-$Oh_n$ edge of Figure~\ref{fig:scaling_verify}(c), Figure~\ref{fig:powerlaw_dual}(b), the upper-left corner of Figure~\ref{fig:mm_shielding}(b) ($Y_{\mathrm{dyn}} \approx 0.45\text{--}0.55$, where $\alpha_{c,\mathrm{mm}} > 1$), and the $\alpha_{c,\mathrm{mm}} \approx 0.66$ boundary in Figure~\ref{fig:mm_shielding}(a) therefore characterize the asymptotic behavior of the reduced fixed-domain ODEs, whereas a physical jet would undergo large-deformation pinch-off well below that linear threshold. At higher consistency, because $\Delta\alpha_{\max} \propto Oh_n^{-1/(n-1)}$ (e.g., $Oh_n \in [20, 100]$ on the right side of Figure~\ref{fig:material_3views}(a), where $\Delta\alpha_{\max} \in [0.046, 0.134]$ for $n = 2.5$, giving $\alpha_c \in [0.13, 0.21]$ with $\alpha_0 = 0.08$), the strong shear-thickening dynamic shielding barrier lies entirely inside the quantitatively valid small-amplitude range.

\subsection{Two-wave beating phase diagram and wavenumber-ratio parity}
\label{subsec:mm_beating}
In Newtonian jets, the relative phase between a fundamental wave and its harmonic has long been used to regulate satellite-droplet formation \citep{Chaudhary1980a,Chaudhary1980b}. In viscoplastic fluids, because the yield criterion destroys linear superposition \citep{Balmforth2025}, superposing two individually subcritical waves can either cooperate to breach the threshold or partially cancel each other's peaks to reinforce stability. Consider a two-wave initial interfacial perturbation with wavenumbers $\kappa_1$ and $\kappa_2 = q\kappa_1$ (integer ratios $q = 2, 3, 4, 5$) and individually subcritical amplitudes $A_1 < A_{c,1}$ and $A_2 < A_{c,2}$:
\begin{equation}
\eta(\vartheta, 0) = A_1\cos\vartheta + A_2\cos(q\vartheta + \Delta\phi).
\end{equation}
By reflection symmetry $\vartheta \to -\vartheta$, phase shifts $\Delta\phi$ and $360^\circ - \Delta\phi$ are physically equivalent, so scanning $\Delta\phi \in [0^\circ, 180^\circ]$ suffices. Computations use radial order $N = 4$: for odd ratios $q = 3, 5$, the half-period anti-symmetry convexity argument of Section~\ref{subsec:mm_laws} guarantees that the pure odd-mode subspace attains the same global static threshold as the full even--odd space; we take $M = 45$ ($8$ odd harmonics of wave~2) for the $q = 3$ in-phase and anti-phase envelopes, $M = 33$ retaining both cosine and sine branches for interior phases $\Delta\phi \in (0^\circ, 180^\circ)$, and $M = 55$ for $q = 5$. For even ratios $q = 2, 4$, all even and odd modes are retained with $M = 30$ and $M = 44$, respectively, using cold-started convex optimization to prevent initial-guess hysteresis near bifurcations. Refining the $q = 3$ truncation to $(M, N) = (57, 5)$ changes the phase boundary by less than $0.05\%$ (Appendix~\ref{app:algos}).

\begin{figure}[htbp]
\centering
\includegraphics[width=0.96\textwidth]{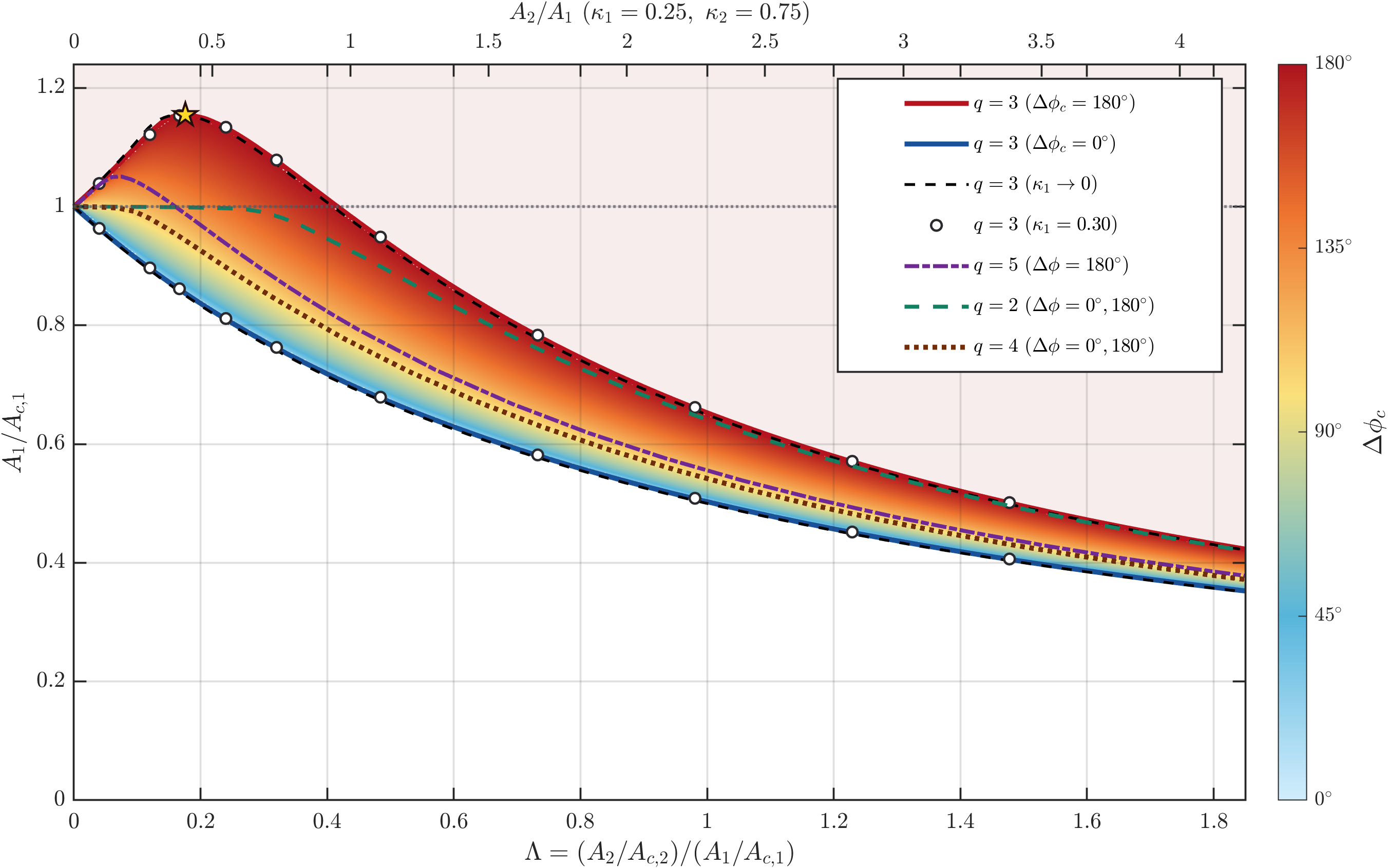}
\caption{Two-wave beating static instability phase diagram ($N = 4$; for $q = 3$, $M = 45$ on the main envelopes and $M = 33$ for interior phases; $M = 30, 44, 55$ for $q = 2, 4, 5$). Bottom axis: normalized capillary driving ratio $\Lambda = (A_2/A_{c,2})/(A_1/A_{c,1})$ (top axis: geometric amplitude ratio $A_2/A_1$ for $\kappa_1 = 0.25$, $\kappa_2 = 0.75$, where $A_{c,2}/A_{c,1} = 2.29$); vertical axis: dimensionless primary-wave critical amplitude $A_1/A_{c,1}$. For the $q = 3$ main diagram, the white region below the blue solid envelope ($\Delta\phi_c = 0^\circ$) is locked at all phases, the pink region above the red solid envelope ($\Delta\phi_c = 180^\circ$) is unstable at all phases, and the central blue-to-red band is phase-sensitive, with the colorbar giving the critical stabilizing phase shift $\Delta\phi_c$ ($\Delta\phi \ge \Delta\phi_c$ locked, $\Delta\phi < \Delta\phi_c$ unstable). The horizontal gray dotted line $A_1/A_{c,1} = 1$ marks the isolated primary-wave threshold; the red dome above it is the anti-phase supercritical locking dome, with a star marker at its peak ($\Lambda = 0.176$, $A_1/A_{c,1} = 1.154$). Black dashed lines and open circles compare the $q = 3$ slender limit ($\kappa_1 \to 0$) and near-cutoff check ($\kappa_1 = 0.30$, $\kappa_2 = 0.90$, $A_{c,2}/A_{c,1} = 5.21$); purple dash-dotted, cyan dashed, and brown dotted curves show the optimal-phase upper bounds for $q = 5$, $2$, and $4$.}
\label{fig:mm_beating}
\end{figure}

Plotting the dimensionless primary-wave threshold $A_1/A_{c,1}$ against the normalized capillary driving ratio $\Lambda \equiv (A_2/A_{c,2})/(A_1/A_{c,1})$, Figure~\ref{fig:mm_beating} presents the two-wave static instability phase diagram. For $q = 3$, the in-phase lower envelope (blue solid curve, $\Delta\phi_c = 0^\circ$) and anti-phase upper envelope (red solid curve, $\Delta\phi_c = 180^\circ$) partition the plane into three regions: the white region below the lower envelope is locked for all phases, the light pink region above the upper envelope is unstable for all phases, and the central colored transition band is phase-sensitive, with the shading denoting the critical stabilizing phase shift $\Delta\phi_c$ ($\Delta\phi \ge \Delta\phi_c$ locked, $\Delta\phi < \Delta\phi_c$ unstable, corresponding to a locking probability $P_{\mathrm{stable}} = 1 - \Delta\phi_c/180^\circ$ under a uniform random phase). Even though varying wavenumber increases the isolated threshold ratio $A_{c,2}/A_{c,1}$ from $1.0$ in the slender limit ($\kappa_1 \to 0$) to $2.29$ in the reference case ($\kappa_1 = 0.25$, $\kappa_2 = 0.75$) and $5.21$ near cutoff ($\kappa_1 = 0.30$, $\kappa_2 = 0.90$), expressing the diagram in $\Lambda$ collapses the envelopes across wavenumbers to within $0.6\%$ relative error.

Comparing the optimal-phase upper envelopes across integer ratios $q$ reveals an even--odd parity dependence arising from the incompressible hydrostatic-pressure degree of freedom. Let $g(\vartheta) \equiv \cos\vartheta + \Lambda\cos(q\vartheta + \Delta\phi)$ denote the normalized slender capillary driving profile. Because a spatially uniform background pressure performs zero work on any volume-conserving flow, static yielding is governed not by $\max|g|$ but by the peak-to-trough half-range $\frac{1}{2}(\max g - \min g)$. For even harmonics ($q = 2, 4$), both $\Delta\phi = 0^\circ$ and $180^\circ$ shift the crest and trough by the same sign; for $\Lambda \le 1/q^2$, this uniform shift is absorbed entirely by the internal hydrostatic pressure, flattening the upper envelope along $A_1/A_{c,1} = 1.000$ with no supercritical strengthening above $1$. In the full 2D calculations, the maximum critical threshold for both $q = 2$ and $q = 4$ is $1.000$, the minimum occurs at $\Delta\phi = 90^\circ$, and $q = 4$ drops faster with $\Lambda$ (down to $0.891$ at $\Lambda = 0.25$). Odd harmonics ($q = 3, 5$) in anti-phase ($\Delta\phi = 180^\circ$), on the other hand, flatten both the crest and the trough simultaneously, raising the threshold above $A_1/A_{c,1} = 1$. The reinforcement is strongest at $q = 3$, peaking at $A_1/A_{c,1} = 1.154$ at $\Lambda = 0.176$ (geometric amplitude ratio $A_2/A_1 = 0.40$ in the reference case, close to the slender analytical maximum $2/\sqrt{3} \approx 1.155$), while the $q = 5$ peak declines to $1.051$ at $\Lambda = 0.075$.

For a general coprime non-integer rational ratio $q = p_2/p_1$ ($p_1 \ge 2$), introducing the common-period coordinate $\bar{\vartheta} \equiv \vartheta/p_1$ shows that the $p_1$ crests and $p_1$ troughs of $\cos(p_1\bar{\vartheta})$ sample $p_1$ equally spaced phases of $\cos(p_2\bar{\vartheta} + \Delta\phi)$ over $\bar{\vartheta} \in [0, 2\pi)$. For $p_1 \ge 3$, every $\Delta\phi$ produces at least one constructively reinforced crest and one constructively deepened trough, so $\frac{1}{2}(\max g - \min g) \ge 1 + \Lambda\cos(\pi/p_1)$ and the slender upper bound satisfies $A_1/A_{c,1} \le [1 + \Lambda\cos(\pi/p_1)]^{-1} < 1$. For $p_1 = 2$ ($p_2$ odd), combining the crest and trough extrema yields $\frac{1}{2}(\max g - \min g) \ge 1 + \frac{1}{2}\Lambda(|\cos\Delta\phi| + |\sin\Delta\phi|) \ge 1 + \frac{1}{2}\Lambda$, bounding the threshold by $(1 + \Lambda/2)^{-1} < 1$. Thus no non-integer rational ratio exhibits supercritical strengthening; as $p_1 \to \infty$, the upper envelope collapses onto the incommensurate slender lower bound $A_1/A_{c,1} = 1/(1+\Lambda)$ and anti-phase stabilization disappears.

To verify these static predictions dynamically, we set $A_1/A_{c,1} = A_2/A_{c,2} = 0.60$ (individually strictly subcritical, $\Lambda = 1$) in the reference pair ($\kappa_1 = 0.25$, $\kappa_2 = 0.75$), where the static in-phase and anti-phase thresholds are $0.503$ and $0.653$, giving $\Delta\phi_c \approx 149.2^\circ$ ($P_{\mathrm{stable}} \approx 0.17$). Because the fundamental $\kappa_1 = 0.25$ carries $m_{\mathrm{u}} = \lfloor 1/0.25 \rfloor = 4$ non-stabilizing modes (three linearly unstable and one neutral, compared with $m_{\mathrm{u}} = 1$ at $\kappa = 0.70$ in Section~\ref{subsec:mm_laws}), following \eqref{eq:vol_bound_main} we integrate the $56$-dimensional first-order system with $M = 27$ ($14$ odd modes $m = 1, 3, \dots, 27$) and $N = 4$ in the half-period anti-symmetric invariant subspace at $Y = 0.015$, $Oh_n = 1.0$, $n = 1.0$, and $\varepsilon = 10^{-6}$ up to the terminal criterion $\alpha_f \equiv \max|\eta|/R_0 = 0.25$. Wave~1 alone, wave~2 alone, and the anti-phase superposition ($\Delta\phi = 180^\circ$) all remain effectively locked through $T = 180$: residual regularization creep induced by $\varepsilon = 10^{-6}$ produces an amplitude drift of only $O(\varepsilon T) \sim 10^{-4}$, matching the unregularized static optimization criterion. Unlike a Newtonian jet, because static locking holds across the full even--odd space, an anti-phase locked state also stays locked against small even-mode perturbations that remain strictly inside the static locking convex set. By contrast, the in-phase superposition ($\Delta\phi = 0^\circ$) yields locally at the constructively reinforced neck and bulge and grows to $\alpha_f = 0.25$ at $T = 49.5$, with a global energy-conservation residual of $2.53\times 10^{-5}$ and a relative difference of only $0.8\%$ from the coarser $(M, N) = (15, 4)$ run ($T = 49.9$).

\subsection{Body-fitted finite-amplitude calibration and asymmetric yielding}
\label{subsec:bf_calib}
The multimode calculations above are formulated on the fixed cylinder $r \in [0, R_0]$ under the small-slope assumption. To quantify finite-amplitude geometric effects, Appendix~\ref{app:body_fitted} introduces the body-fitted radial coordinate $\zeta \equiv r/R(\tilde{z}) \in [0, 1]$ and builds a variable-boundary static IRLS solver ($M = 16$, $N = 6$) incorporating exact curved-surface flux conservation, full nonlinear capillary curvature forces, and weak enforcement of zero tangential shear stress on the curved free surface (pointwise incompressibility and finite-difference operator checks are given in Appendix~\ref{app:algos}). At very small amplitude ($\alpha_1 = 10^{-4}$, $\kappa = 0.70$), this body-fitted shifted-Legendre solver (with weakly enforced zero shear stress) gives $C_y = 1.875688$, agreeing to six significant digits with the fixed-domain even-power solver of Section~\ref{sec:multimode_framework} (with strongly enforced zero shear stress) at the same active odd-mode truncation ($m \le 15$, $N = 6$; corresponding to $M = 16$ with even and odd modes in the body-fitted solver), providing cross-verification between two distinct coordinate mappings and boundary implementations.

\begin{figure}[htbp]
\centering
\includegraphics[width=0.98\textwidth]{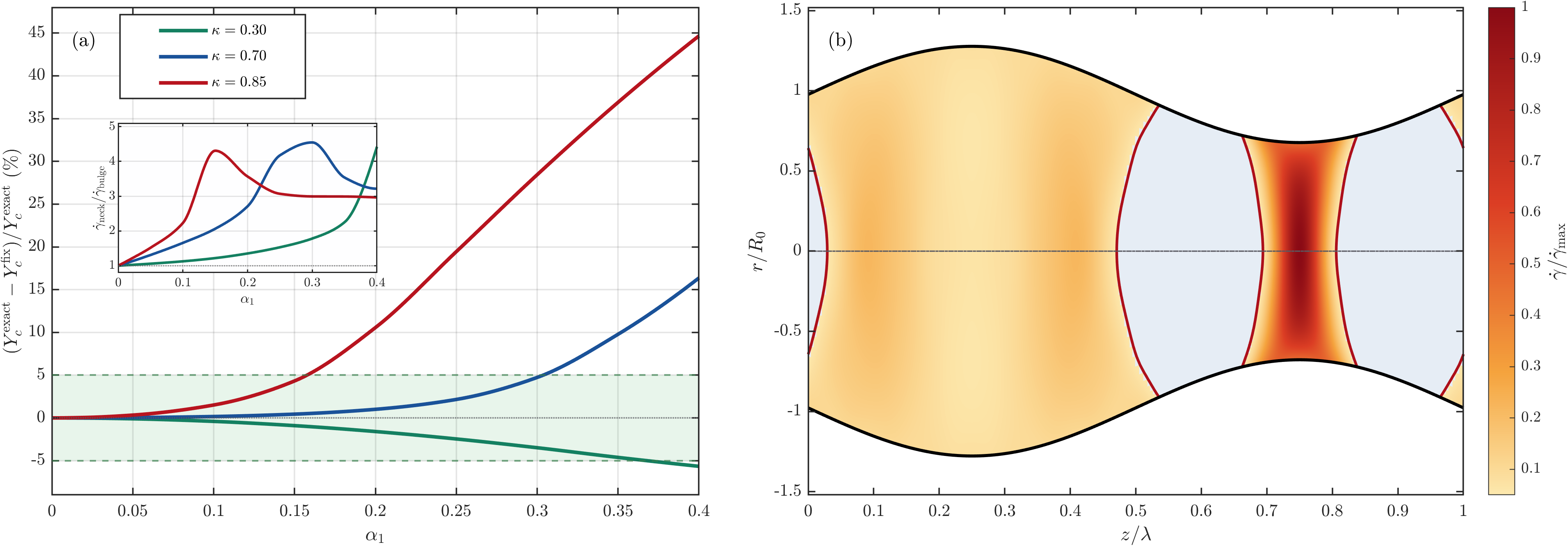}
\caption{Finite-amplitude static calibration and asymmetric 2D yielding in body-fitted coordinates ($\zeta = r/R(\tilde{z})$, $M = 16$, $N = 6$). (a) Fixed-domain relative error $(Y_c^{\mathrm{exact}} - Y_c^{\mathrm{fix}})/Y_c^{\mathrm{exact}}$ versus $\alpha_1$ for $\kappa = 0.30$ (cyan), $0.70$ (blue), and $0.85$ (red); green dashed lines and green shading mark the $\pm 5\%$ accuracy band, and the horizontal gray dotted line marks zero error. The inset shows the neck-to-bulge peak strain-rate ratio $\dot{\gamma}_{\mathrm{neck}}/\dot{\gamma}_{\mathrm{bulge}}$ in matching colors, relative to the small-amplitude symmetric limit $1$ (gray dotted line). (b) Normalized 2D strain-rate field $\dot{\gamma}/\dot{\gamma}_{\max}$ in the exact curved domain at $\kappa = 0.70$, $\alpha_1 = 0.30$: outer black solid lines denote the curved free surface ($R_{\max} = 1.28 R_0$ at the crest, $R_{\min} = 0.68 R_0$ at the trough), the horizontal dash-dotted line $r/R_0 = 0$ is the symmetry axis, red solid lines trace the yield boundary ($\dot{\gamma}/\dot{\gamma}_{\max} = 0.05$), yellow-to-red shading shows the diffuse compressive bulge and focused extensional neck, and gray regions denote the two unyielded rigid plugs.}
\label{fig:body_fitted}
\end{figure}

Defining the relative error of the fixed-domain model as $(Y_c^{\mathrm{exact}} - Y_c^{\mathrm{fix}})/Y_c^{\mathrm{exact}}$ (where positive values mean the curved free surface requires a higher yield stress to remain locked, i.e., is more unstable than predicted by the fixed-domain model), Figure~\ref{fig:body_fitted}(a) plots the error calibration curves over $\alpha_1 \in [0.02, 0.40]$ for $\kappa = 0.30$, $0.70$, and $0.85$. Within the weakly nonlinear range $\alpha_1 \le 0.10$, the relative error remains below $1.6\%$ across all three wavenumbers ($-0.40\%$, $+0.17\%$, and $+1.51\%$ at $\alpha_1 = 0.10$), confirming that the fixed-domain phase diagrams computed at $\alpha_0 = 0.08$ lie inside the quantitatively accurate regime.

At larger amplitudes, the wavenumbers diverge. At the dominant unstable wavenumber $\kappa = 0.70$, total error grows slowly. Feeding the exact nonlinear curvature force into the flat-domain operator separates the two error mechanisms and reveals substantial cancellation between nonlinear curvature enhancement (destabilizing) and increased plastic dissipation from cross-sectional variation (stabilizing at moderate amplitude). By volume conservation, $R_{\max}^2 + R_{\min}^2 = 2R_0^2\bigl(1 + \frac{1}{2}\alpha_1^2\bigr) > 2R_0^2$, so the extra load-bearing cross-section of the thickened crest initially outweighs neck thinning: at $\alpha_1 = 0.20$ and $0.30$, curvature corrections ($+4.39\%$ and $+9.65\%$) and variable-cross-section corrections ($-3.38\%$ and $-4.91\%$) cancel to net relative errors of $+1.01\%$ and $+4.74\%$. At $\alpha_1 = 0.40$, however, the neck cross-sectional area shrinks to $R_{\min}^2 \approx 0.31 R_0^2$ ($R_{\min} = 0.56 R_0$); geometric cross-sectional weakening and plastic localization in the neck overtake crest thickening. The cross-section contribution then turns destabilizing ($+0.99\%$), and the net error rises to $+16.37\%$. Near cutoff ($\kappa = 0.85$), where the linear capillary drive $(1 - \kappa^2)$ is weak, nonlinear curvature corrections dominate immediately (paralleling the finite-amplitude upward shift of the cutoff wavenumber in weakly nonlinear Newtonian jet theory; \citealp{Yuen1968}), lifting the net error to $10.6\%$ at $\alpha_1 = 0.20$ and $28.4\%$ at $\alpha_1 = 0.30$. For the $q = 3$ two-wave case ($\kappa_1 = 0.25$, $\kappa_2 = 0.75$, $\Lambda = 0.18$), finite-amplitude crest--trough asymmetry degrades exact anti-phase cancellation, lowering the optimal reinforcement peak $A_1/A_{c,1}$ from $1.15$ at $\alpha_1 = 0.02$ to $1.11$ at $\alpha_1 = 0.10$ and $1.06$ at $\alpha_1 = 0.18$.

Large amplitude also breaks small-amplitude crest--trough symmetry in the yield field. Figure~\ref{fig:body_fitted}(b) plots the 2D strain-rate distribution in the exact curved domain at $\kappa = 0.70$ and $\alpha_1 = 0.30$. Narrowing of the trough cross-section forces the same axial volume flux through a smaller area, intensifying the local extensional velocity gradient in the neck; yet global incompressible flux conservation requires the fluid expelled from the trough to enter the crest, so the bulge does not lock as a rigid body but sustains broad, diffuse compressive yielding. Under these conditions, the trough contracts into a narrow, intense extensional hinge whose peak strain rate reaches $4.5$ times that of the bulge (inset of Figure~\ref{fig:body_fitted}(a); bulge-to-neck peak ratio $0.22$), separated from the crest by two unyielded rigid plugs.

\section{Discussion and conclusions}
\label{sec:conclusions}

We have investigated the capillary instability of incompressible Herschel--Bulkley free cylindrical jets using two complementary formulations: a zero-order single-mode analytical reduction and a two-dimensional multimode variational inequality. Because the shear-free surface enforces extension-dominated kinematics across the entire unstable wavenumber band, the single-mode equation already captures the governing static and dynamic mechanisms. It yields explicit scaling laws for the static threshold, near-threshold growth bifurcation, subcritical inertial triggering boundary, and crossover Ohnesorge number, and reduces the multi-parameter dynamic criterion in the amplitude-deficit phase plane to a one-parameter master ODE depending only on $n$. Competition between kinetic energy ($\propto v^2$) and power-law viscous dissipation work ($\propto v^n$) establishes the critical boundary $n = 2$ independent of the reference strain-rate convention, producing absolute dynamic shielding on the strongly shear-thickening side and low-to-high-speed rheological inversion across fixed-$Oh_n$ fluid families. Within the 2D multimode framework, axial harmonic localization drives the static threshold from the single-mode upper bound $4\sqrt{3}/\pi$ down to the slender limit $\sqrt{3}$ at rate $O(M^{-2})$ while adding $+1/2$ to the near-threshold onset-rate exponent, shifting the logarithmic viscoplastic incubation-time boundary from $n = 1$ (single mode) to $n = 2$. At finite wavenumbers, radial flow introduces 2D shear that flares the internal yield fronts outward into hourglass shapes and elevates the non-slender static threshold. In two-wave beating, the incompressible hydrostatic-pressure degree of freedom precludes supercritical strengthening for all even harmonics and non-integer rational ratios, restricting anti-phase crest--trough cancellation to odd-integer harmonics (peaking at $q = 3$). Body-fitted variable-boundary calibration quantifies the weakly nonlinear validity window of the fixed-domain model and reveals the flux-conserving neck-focused, bulge-diffuse asymmetric yield structure at large amplitude.

Interpreting $n > 2$ absolute dynamic shielding physically requires comparing the ideal HB constitutive law with experiments on dense suspensions. First, the shielding barrier scales with wavenumber as $Y_{\mathrm{shield}}(\kappa) \propto \kappa^{-\frac{n}{n-1}}$; it therefore holds for a prescribed wavenumber $\kappa > 0$ (or for the smallest wavenumber $\kappa_{\min}$ admitted by a finite filament length), whereas no finite shielding cap exists in the infinitely long-wave limit $\kappa \to 0^+$ where the characteristic strain rate vanishes. Second, real shear-thickening suspensions (such as cornstarch or dense silica dispersions) can attain local power-law slopes exceeding $2$ or approach discontinuous shear thickening near frictional contact transitions \citep{Brown2014,Wyart2014}, and stretching-filament experiments observe inhibited thinning, dilatant jamming, and elevated normal stresses at high extension rates \citep{Smith2010,Roche2011}. However, this high-slope regime spans only a finite strain-rate window $\dot{\gamma} \in [\dot{\gamma}_1, \dot{\gamma}_2]$, above which particle elasticity, slip, or brittle fracture terminates pure power-law stiffening. The infinite-velocity absolute shielding of the ideal power-law model thus corresponds physically to a pronounced inertial penetration plateau: as long as the impact strain rate remains inside the strongly shear-thickening window, increasing impact velocity yields saturating amplitude increments, whereas impact beyond the upper rate cutoff can breach the plateau or induce brittle fracture.

Several physical limitations of the model should be noted. Dynamic multimode simulations adopt a fixed cylindrical domain and small-amplitude kinematics, which our body-fitted static calibration confirms accurate within $1.6\%$ for $\alpha_1 \le 0.10$ across $\kappa \in [0.30, 0.85]$ (and up to $\alpha_1 \le 0.20$ at the dominant wavenumber $\kappa \approx 0.70$). In high-consistency regimes (e.g., $Oh_n \in [20, 100]$), the dynamic shielding barrier falls cleanly inside this quantitatively reliable range. High-impact or very low-$Oh_n$ regions of the phase diagrams corresponding to $\alpha_c \gtrsim 0.3$ (or exceeding the monochromatic geometric pinch-off limit $\alpha_{\mathrm{pinch}} \approx 0.817$), however, reflect only the asymptotic behavior of the reduced fixed-domain ODEs and do not capture terminal large-deformation necking ($\alpha \to 1$), self-similar pinch-off singularities \citep{Eggers1993,Suryo2006,Eggers2008}, or nonlocal microscale rheology \citep{Louvet2014}. We have also omitted external aerodynamic shear \citep{Lin2003}, gravitational stretching, jet rotation, thixotropy, and elastic deformation below the yield stress \citep{Saramito2009,Bonn2017,Moschopoulos2023}; recent slender analyses show that sub-yield elasticity can revive an elastic Rayleigh--Plateau instability above a critical elastocapillary threshold, even below the plastic yield limit \citep{Shemilt2026}. Coupling the body-fitted variational structure of Appendix~\ref{app:body_fitted} with a time-evolving moving-boundary mass matrix and elastoviscoplastic constitutive laws, alongside full 2D finite-element or interface-tracking simulations of terminal pinch-off, is left for future work.

\section*{Acknowledgments}
The authors sincerely thank Prof.\ Xiangming Zhang for helpful discussions, constructive advice, and generous encouragement throughout the development of this work. J.R.\ thanks Huidan Tan for thoughtful suggestions on manuscript structure and for her steady moral support, and is deeply grateful to his parents for their quiet trust and understanding.

\section*{Data availability}
The MATLAB scripts and numerical data supporting the findings of this study are available from the corresponding author upon reasonable request.

\appendix

\section{Full-band accuracy checks of the single-mode model and slender yielded-zone width}
\label{app:validity}

\subsection{Higher-order truncation checks for kinetic and surface energy}
Let $\Omega = \{0 \le \tilde{z} \le L,\ 0 \le r \le R(\tilde{z}, t)\}$ denote the exact fluid domain, and write the total velocity as $u_z = U_0 + \tilde{u}_z$, $u_r = \tilde{u}_r$ (with $\tilde{u}_z = u_z^{(1)} + u_z^{(2)} + \cdots$ retaining all higher-order perturbations). The total kinetic energy over one wavelength decomposes exactly as
\begin{equation}
E_k = \frac{1}{2}\rho U_0^2\int_\Omega \mathrm{d}V + \rho U_0\int_\Omega \tilde{u}_z\,\mathrm{d}V + \frac{1}{2}\rho\int_\Omega \bigl(\tilde{u}_z^2 + \tilde{u}_r^2\bigr)\,\mathrm{d}V.
\end{equation}
By volume conservation, the first term is identically constant, $\frac{1}{2}\rho\pi R_0^2 L U_0^2$, to all orders in amplitude. For a periodic free jet with zero external shear stress, total axial momentum per wavelength is conserved identically ($\int_\Omega \rho u_z\,\mathrm{d}V \equiv \rho\pi R_0^2 L U_0$), so the second cross-integral vanishes to every order in $A$ and introduces neither second-order velocity nor moving-boundary upper-limit errors at $O(A^2)$. Because the integrand of the third term is already $O(A^2)$, replacing the radial upper limit $R(\tilde{z}, t)$ with $R_0$ incurs at most $O(A^3)$ error; hence the perturbation kinetic energy \eqref{eq:Ek_Es_1m} is closed at $O(A^2)$. For the surface energy, the $O(A^3)$ term in a monochromatic expansion is proportional to $\int_0^L \cos\vartheta\sin^2\vartheta\,\mathrm{d}\tilde{z} \equiv 0$, so the quadratic surface energy \eqref{eq:Ek_Es_1m} is accurate through $O(A^4)$. Finally, the static threshold $\alpha_c = \mu_y/\omega_0^2 = \frac{4\sqrt{3}}{\pi}\frac{Y}{1-\kappa^2}$ used in all Section~\ref{sec:single_mode} stability diagrams follows directly from the single-mode equation~\eqref{eq:ode_nd} (where the inertial factor $D(\kappa)$ cancels between numerator and denominator) without invoking $\kappa \ll 1$.

\subsection{Full-band error from neglecting radial variation of axial velocity in three limits}
In a shear-free cylindrical jet, axisymmetry at $r = 0$ and zero shear stress at $r = R$ keep the axial velocity nearly uniform across the radius. Below we compare the single-mode approximation $u_z(r, \tilde{z}, t) \approx u_z(\tilde{z}, t)$ against exact 3D solutions retaining full radial variation in three limiting cases.

In the inviscid limit ($Oh_n = 0$, $Y = 0$), the exact Bessel factor of \citet{Rayleigh1878} and the single-mode inertial factor expand as
\begin{equation}
\kappa\frac{I_1(\kappa)}{I_0(\kappa)} = \frac{\kappa^2}{2}\!\left(1 - \frac{\kappa^2}{8} + \frac{\kappa^4}{48} - \cdots\right),
\qquad
\frac{\kappa^2}{2\bigl(1 + \kappa^2/8\bigr)} = \frac{\kappa^2}{2}\!\left(1 - \frac{\kappa^2}{8} + \frac{\kappa^4}{64} - \cdots\right).
\end{equation}
They agree through $O(\kappa^4)$; the relative error in $\sigma^2$ is $0.11\%$ at $\kappa = 0.70$ ($0.06\%$ in $\sigma$) and $0.44\%$ at the cutoff $\kappa = 1.0$.

In the creeping Newtonian limit ($Oh_1 \to \infty$, $n = 1$, $Y = 0$), the exact 3D Stokes growth rate of \citet{Rayleigh1892} is
\begin{equation}
\sigma_{\mathrm{Stokes}} = \frac{\gamma}{2\mu R_0}\,\frac{1 - \kappa^2}{\kappa^2\,\dfrac{I_0(\kappa)^2}{I_1(\kappa)^2} - \kappa^2 - 1},
\qquad
\kappa^2\,\frac{I_0(\kappa)^2}{I_1(\kappa)^2} - \kappa^2 - 1 = 3 + \frac{\kappa^4}{48} + O(\kappa^6).
\end{equation}
The $O(\kappa^2)$ term in the exact denominator vanishes identically; the constant single-mode denominator $3$ differs from the exact value ($3.00471$ at $\kappa = 0.70$, $3.0185$ at $\kappa = 1.0$) by only $0.16\%$ at $\kappa = 0.70$ and $0.61\%$ at $\kappa = 1.0$.

In the non-Newtonian HB regime ($Y > 0$, $n \neq 1$), we construct a self-similar radial profile satisfying both the kinematic and shear-free surface conditions, $u_z - U_0 = -\frac{2\dot{A}}{\kappa}\phi(\xi; \beta)\sin\vartheta$ with $\phi(\xi; \beta) = 1 + \frac{\kappa^2}{8}(1 - 2\xi^2) + \beta(2 - 6\xi^2 + 3\xi^4)$, integrate continuity for $u_r$, and retain all four strain-rate components including $\dot{\gamma}_{rz}$. Defining the dimensionless plastic dissipation coefficient $\widehat{W}_y \equiv W_y/(R_0 L\tau_y|\dot{A}|) = \pi C_y$ (zero-order single-mode value $\widehat{W}_y^{(0)} = 4\sqrt{3} \approx 6.92820$), variational optimization over $\beta$ is summarized in Table~\ref{tab:radial_check}. Over $0 < \kappa \le 0.99$, radial profile curvature and shear rate alter $\widehat{W}_y$ by at most $0.12\%$ ($0.03\%$ at $\kappa = 0.70$), with the optimal $\beta^*$ adding less than $0.015\%$. At $\kappa = 0.70$, the corresponding relative errors in power-law viscous dissipation $W_v$ are $0.08\%$, $0.17\%$, and $0.29\%$ for $n = 0.5$, $1.0$, and $1.5$.

\begin{table}[htbp]
\centering
\small
\caption{Plastic dissipation coefficient and inertial factor of the self-similar shear-free radial profile $\phi(\xi; \beta)$ compared with the zero-order single-mode limit ($\phi \equiv 1$, $\widehat{W}_y^{(0)} = 4\sqrt{3} \approx 6.92820$).}
\label{tab:radial_check}
\vspace{4pt}
\renewcommand{\arraystretch}{1.2}
\begin{tabular}{cccccc}
\toprule
$\kappa$ & $\widehat{W}_y(\beta=0)$ & Rel.\ error in $\widehat{W}_y$ & Optimal $\beta^*$ shift & $D_0$ & $D(\beta=0)$ \\
\midrule
0.10 & 6.92838 & $+0.003\%$ & $-0.0000\%$ & 1.00125 & 1.00125 \\
0.50 & 6.92879 & $+0.008\%$ & $-0.0003\%$ & 1.03125 & 1.03223 \\
0.70 & 6.93010 & $+0.027\%$ & $-0.0021\%$ & 1.06125 & 1.06504 \\
0.85 & 6.93239 & $+0.060\%$ & $-0.0063\%$ & 1.09031 & 1.09859 \\
0.99 & 6.93628 & $+0.117\%$ & $-0.0143\%$ & 1.12251 & 1.13783 \\
\bottomrule
\end{tabular}
\end{table}

\subsection{Axial width of the yielded zone in the slender limit}
From \eqref{eq:static_force} and symmetry ($C_0 = 0$), the effective extensional stress in a slender jet is $\sigma_E(\vartheta) = -\frac{\gamma}{R_0}(1-\kappa^2)\alpha\cos\vartheta$. Applying the yield criterion $|\sigma_E| > \sqrt{3}\tau_y$ for $\alpha > \alpha_c^{\mathrm{slender}}$ defines the axial yielded half-angle $\vartheta_y \equiv \arccos(\alpha_c^{\mathrm{slender}}/\alpha) \in (0, \pi/2)$. Within one wavelength, the axial width $\ell_y$ of each yielded crest or trough segment, the length $\ell_{\mathrm{plug}}$ of each nodal rigid plug, and the total yielded volume fraction $f_y$ are
\begin{equation}
\ell_y = \frac{2}{k}\arccos\!\left(\frac{\alpha_c^{\mathrm{slender}}}{\alpha}\right),
\qquad
\ell_{\mathrm{plug}} = \frac{\pi - 2\vartheta_y}{k},
\qquad
f_y = \frac{2}{\pi}\arccos\!\left(\frac{\alpha_c^{\mathrm{slender}}}{\alpha}\right).
\end{equation}
Immediately above the static threshold ($\alpha = \alpha_c^{\mathrm{slender}} + \Delta\alpha$, $\Delta\alpha \ll \alpha_c^{\mathrm{slender}}$), $\ell_y \approx \frac{2}{k}\sqrt{2\Delta\alpha/\alpha_c^{\mathrm{slender}}}$ and yielding is confined to narrow bands around the crest and trough; when $\alpha \gg \alpha_c^{\mathrm{slender}}$, $f_y \to 1$ and the yielded zone expands toward the full-domain single-mode picture.

\section{Generalized mass matrix example and numerical implementation}
\label{app:algos}

\subsection{Explicit \texorpdfstring{$N = 3$}{N=3} mass matrix and high-order orthogonalization}
At the simplest non-trivial radial truncation $N = 3$, each axial mode retains one internal basis function $q_3(\xi) = 2\xi^2 - 3\xi^4 + \xi^6$ with velocity vector $\bm{v}_m = (\dot{a}_m,\ A_{m,3})^{\mathrm{T}}$. Integrating \eqref{eq:mm_M_entry} term by term gives the constant $2\times 2$ generalized mass matrix
\begin{align}
M_{11} &= \pi\rho R_0^2 L\left(\frac{2}{\kappa_m^2} + \frac{1}{4} + \frac{\kappa_m^2}{32} + \frac{\kappa_m^4}{1536}\right),
\qquad
M_{12} = M_{21} = -\pi\rho R_0^2 L\left(\frac{\kappa_m}{4} + \frac{\kappa_m^3}{120}\right), \notag\\
M_{22} &= \pi\rho R_0^2 L\left(\frac{8}{5} + \frac{13}{120}\kappa_m^2\right).
\end{align}
Setting $A_{m,3} = 0$ and dropping the short-wave $\xi^4$ terms $\frac{\kappa_m^2}{32} + \frac{\kappa_m^4}{1536}$ recovers the single-mode kinetic energy $\frac{\rho\pi L}{k_m^2}(1 + \kappa_m^2/8)\dot{a}_m^2$. When $N \ge 7$, near-collinearity of raw even powers $\xi^{2j}$ on $[0, 1]$ elevates the condition number of $\bm{M}_m$; performing a one-time Gram--Schmidt orthogonalization of the internal basis $\{q_3, \dots, q_N\}$ with respect to the kinetic-energy inner product $\langle f, g\rangle_m \equiv \int_0^1[\kappa_m^2 fg/\xi + f'g'/\xi]\,\mathrm{d}\xi$ preserves the expansion subspace while reducing the internal mass sub-block to the identity matrix.

\subsection{Single-mode and multimode numerical solvers and verification benchmarks}
For the single-mode phase-plane separatrix $u_{\mathrm{sep}}(v)$, the exact straight-line solution \eqref{eq:origin_asymp} is used at $n = 1$. For $n \neq 1$, the initial velocity $v_\epsilon$ is chosen adaptively so that the omitted origin-asymptotic terms have relative size $\varepsilon_{\mathrm{init}} \le 10^{-6}$ and $v_\epsilon \le 10^{-6}v_0$ (specifically, $\frac{\omega_0^2}{(2-n)\mu_v^2}v_\epsilon^{2-2n} \le 10^{-6}$ for $0 < n < 1$, and $\frac{\mu_v}{\omega_0}v_\epsilon^{n-1} \le 10^{-6}$ for $n > 1$; across $n \to 1$ and full parameter sweeps, we use the unified rationalized start $u_\epsilon = \frac{2 v_\epsilon}{\mu_{\mathrm{eff}} + \sqrt{\mu_{\mathrm{eff}}^2 + 4\omega_0^2}}$ with piecewise local damping $\mu_{\mathrm{eff}} \equiv (2-n)\mu_v v_\epsilon^{n-1}$ for $0 < n < 1$ and $\mu_{\mathrm{eff}} \equiv \mu_v v_\epsilon^{n-1}$ for $n \ge 1$, which automatically recovers all three origin asymptotics while avoiding numerical underflow). Equation~\eqref{eq:du_dv} is then integrated forward once using an adaptive explicit Runge--Kutta solver (\texttt{ode45}, relative tolerance $10^{-9}\text{--}10^{-10}$, absolute tolerance $10^{-12}$). To evaluate the absolute shielding depth $\Delta\alpha_{\max} = u_{\mathrm{sep}}(\infty)$ for $n > 2$, integration up to a large cutoff $v_{\max}$ is closed with the analytical tail $\int_{v_{\max}}^\infty \frac{v\,\mathrm{d}v}{\mu_v v^n} = \frac{v_{\max}^{2-n}}{(n-2)\mu_v}$. To compute $\sigma_{\mathrm{eff}}$ in the statically unstable zone for $0 < n < 1$, where $-n\mu_v v^{n-1}$ has a stiff derivative singularity at $v \to 0^+$, an initial analytical step $\Delta T_0$ using $a_0 = \omega_0^2(\alpha_0 - \alpha_c)$ (satisfying $\Delta T_0 \ll (a_0^{1-n}/\mu_v)^{1/n}$ and $\frac{1}{2}a_0\Delta T_0^2 \ll \alpha_0 - \alpha_c$) moves the trajectory off the origin before \texttt{ode15s} integrates to $\alpha_f = 0.5$ with an analytical Jacobian. In the single-mode benchmarks of Figure~\ref{fig:scaling_verify}, the near-threshold growth-time slope at $n = 0.5$ is $-1.0003$ (maximum relative difference $1.1\times 10^{-6}$ from the full analytical integral), the maximum relative deviations of the subcritical triggering boundaries from the viscoplastic asymptote at $n = 0.5$ and $1.0$ are $0.12\%$ and $0.24\%$, and the prefactor of $\Delta\alpha_{\max}$ at $n = 2.5$ remains constant to $13$ significant digits over $Oh_n \in [10^{-2}, 30]$.

Operator and convergence checks for the multimode and body-fitted frameworks are summarized as follows. The analytical $N = 3$ generalized mass matrix matches Gauss quadrature to relative difference $5.43\times 10^{-16}$; the maximum pointwise incompressibility residual of the fixed-domain 2D velocity field is $7.11\times 10^{-15}$; and in the single-mode Newtonian Stokes limit, $N = 5$ reproduces the exact 3D Bessel denominator of \citet{Rayleigh1892} to $8.8\times 10^{-16}$. Static IRLS optimization (final smoothing parameter $\varepsilon_{\mathrm{IRLS}} = 5\times 10^{-6}$) at $\kappa = 0.70$, $N = 5$ converges monotonically across axial truncations $M = 1, 5, 9, 13, 19, 25$ as $C_y = 2.2058, 1.9138, 1.8787, 1.8762, 1.8754, 1.8753$ (a relative change of only $0.006\%$ from $M = 19$ to $25$), and radial refinement from $N = 5$ to $7$ at $M = 15$ changes $C_y$ by less than $0.008\%$. For the $q = 3$ two-wave benchmark, refining $(M, N) = (45, 4)$ to $(57, 5)$ shifts $A_{c,2}/A_{c,1}$ by $0.040\%$, and shifts both the supercritical dome peak and the equal-drive point by less than $0.005\%$. Dynamic $MN$-dimensional stiff integration uses the Bercovier--Engelman regularized potential \eqref{eq:reg_potential} (whose truncation stability is governed by the uniform tail bound \eqref{eq:vol_bound_main}); the analytical Jacobian matches central finite differences to $3.72\times 10^{-10}$, and total energy--dissipation conservation residuals across all runs lie between $2.5\times 10^{-5}$ and $5\times 10^{-4}$. At $\kappa = 0.70$, $Y = 0.020$, $Oh_n = 1.0$, $n = 1.0$, and $\varepsilon = 10^{-5}$, the growth time from $\alpha_1 = 0.10$ to $0.20$ converges across $M = 5, 9, 13$ ($N = 4$) as $T_{\mathrm{grow}} = 25.411, 25.366, 25.358$ ($0.031\%$ change from $M = 9$ to $13$), while reducing $\varepsilon$ from $10^{-5}$ to $10^{-6}$ shifts $T_{\mathrm{grow}}$ by only $0.035\%$. In the multimode bisection scans of Figure~\ref{fig:mm_shielding} ($\varepsilon = 10^{-5}$, denoting the multimode static threshold at trial $Y$ by $\alpha_{c,\mathrm{mm}} \equiv C_y(\kappa)Y/(1-\kappa^2)$), a trajectory is classified as dynamically triggered if within $T \in [0, 100]$ the fundamental amplitude crosses $\max(1.06\,\alpha_{c,\mathrm{mm}}, \alpha_0 + 0.05)$ or reaches $\max_T\alpha_1(T) \ge 1.01\,\alpha_{c,\mathrm{mm}}$ (or terminates with $V_{1,1} > 3\times 10^{-4}$ and $\alpha_1 > 0.98\,\alpha_{c,\mathrm{mm}}$), and as dynamically arrested if the velocity falls below $v_{\mathrm{arrest}} = 3\times 10^{-4}$ prior to crossing the threshold. For the body-fitted variable-boundary solver of Appendix~\ref{app:body_fitted} tested at $(\kappa = 0.70, \alpha_1 = 0.30, M = 16, N = 6)$, the maximum pointwise incompressibility residual is $1.56\times 10^{-16}$, the nonlinear generalized capillary force agrees with central differences of the surface energy to $2.61\times 10^{-9}$, and all four physical-coordinate $(r, \tilde{z})$ strain-rate components match finite differences to $1.70\times 10^{-10}$.

\section{Elementary proofs of the higher-mode volume bound and static convergence estimate}
\label{app:mm_proofs}

\subsection{\texorpdfstring{$O(1/K^2)$}{O(1/K2)} truncation bound on the higher-mode volume correction}
For a prescribed fundamental wavenumber $\kappa \in (0, 1)$ and finite-energy initial state (with initial total energy $E_0$ independent of, or uniformly bounded in, the total truncation $M$), let $m_{\mathrm{u}} = \lfloor 1/\kappa \rfloor$ be the number of non-stabilizing (unstable or neutral) modes in one wavelength. Then $\kappa_m^2 - 1 \le 0$ for $1 \le m \le m_{\mathrm{u}}$ and $\kappa_m^2 - 1 > 0$ for $m \ge m_{\mathrm{u}} + 1$. From the energy dissipation identity $\frac{\mathrm{d}}{\mathrm{d}t}(\Delta E_k + \Delta E_s^{(2)}) = -W \le 0$ of \eqref{eq:mm_vi} and $\Delta E_k(t) \ge 0$, every $t \in [0, T]$, $N \ge 2$, and $M > m_{\mathrm{u}}$ satisfies
\begin{equation}
\sum_{m = m_{\mathrm{u}} + 1}^{M}\frac{\pi\gamma L}{2 R_0}(\kappa_m^2 - 1)\,a_m(t)^2
\le E_0 + \sum_{m=1}^{m_{\mathrm{u}}}\frac{\pi\gamma L}{2 R_0}(1 - \kappa_m^2)\,a_m(t)^2
\le M_0,
\end{equation}
where $M_0 = E_0 + \sum_{m=1}^{m_{\mathrm{u}}}\frac{\pi\gamma L}{2 R_0}(1 - \kappa_m^2)\max_{[0,T]} a_m^2$ depends only on the initial energy and the amplitude bound of the non-stabilizing low modes on $[0, T]$, independent of $(M, N)$. For any cutoff $K \ge m_{\mathrm{u}}$ (so that $(K+1)\kappa > 1$) and any $M > K$, every $m \in [K+1, M]$ satisfies $\kappa_m^2 - 1 \ge (K+1)^2\kappa^2 - 1 > 0$ and $(\kappa_m^2 - 1)a_m^2 \ge 0$. Hence
\begin{align}
\sum_{m = K+1}^{M} a_m(t)^2
&\le \frac{1}{(K+1)^2\kappa^2 - 1}\sum_{m = K+1}^{M}(\kappa_m^2 - 1)\,a_m(t)^2 \notag\\
&\le \frac{1}{(K+1)^2\kappa^2 - 1}\sum_{m = m_{\mathrm{u}} + 1}^{M}(\kappa_m^2 - 1)\,a_m(t)^2
\le \frac{2 R_0 M_0}{\pi\gamma L\bigl[(K+1)^2\kappa^2 - 1\bigr]},
\end{align}
which establishes \eqref{eq:vol_bound_main}.

\subsection{Two-sided \texorpdfstring{$O(M^{-2})$}{O(1/M2)} sandwich bound for the slender static threshold}
In the slender limit (retaining only the leading $\xi^2$ term, setting internal coefficients to zero, and omitting the minor shear component $\dot{\gamma}_{rz}$), for a single-mode initial perturbation $a_1(0) = A_0$, $a_{m \ge 2}(0) = 0$, let $S(\vartheta) = \sum_{m=1}^{M}\hat{w}_{m,1}\cos(m\vartheta) \in \mathcal{T}_M$, where $\mathcal{T}_M \equiv \operatorname{span}\{\cos\vartheta, \dots, \cos(M\vartheta)\}$ is the space of zero-mean cosine polynomials of degree $M$. Substituting into the static locking condition \eqref{eq:mm_static_lock} and normalizing $\hat{w}_{1,1} = \frac{1}{\pi}\int_0^{2\pi} S\cos\vartheta\,\mathrm{d}\vartheta = 1$ gives the critical dimensionless amplitude $\alpha_{c,M} = C_y^{(M)}\frac{Y}{1-\kappa^2}$, with
\begin{equation}
C_y^{(M)} \equiv \sqrt{3}\,\inf_{\substack{S \in \mathcal{T}_M \\ \frac{1}{\pi}\int_0^{2\pi} S\cos\vartheta\,\mathrm{d}\vartheta = 1}} \frac{1}{\pi}\int_0^{2\pi} |S(\vartheta)|\,\mathrm{d}\vartheta.
\end{equation}

For the strict lower bound, any nonzero trigonometric polynomial $S(\vartheta)$ has only finitely many zeros on $[0, 2\pi)$, while $|\cos\vartheta| < 1$ everywhere except $\vartheta = 0, \pi$. Therefore every admissible $S \in \mathcal{T}_M$ satisfies
\begin{equation}
1 = \frac{1}{\pi}\int_0^{2\pi} S(\vartheta)\cos\vartheta\,\mathrm{d}\vartheta
\le \frac{1}{\pi}\int_0^{2\pi} |S(\vartheta)|\,|\cos\vartheta|\,\mathrm{d}\vartheta
< \frac{1}{\pi}\int_0^{2\pi} |S(\vartheta)|\,\mathrm{d}\vartheta.
\end{equation}
By compactness of closed balls in the finite-dimensional space $\mathcal{T}_M$, the infimum is attained in $\mathcal{T}_M$, giving $C_y^{(M)} > \sqrt{3}$ for every finite $M \ge 1$.

For the explicit upper bound, we use the extremal non-negative trigonometric polynomial of \citet{Fejer1916}. Set $q_j = \sin\bigl(\frac{(j+1)\pi}{M+2}\bigr)$ for $j = 0, \dots, M$ (with $q_{-1} = q_{M+1} = 0$). Multiplying the identity $q_{j-1} + q_{j+1} = 2\cos\bigl(\frac{\pi}{M+2}\bigr)q_j$ by $q_j$ and summing over $j = 0, \dots, M$ gives
\begin{equation}
\frac{\sum_{j=0}^{M-1} q_j q_{j+1}}{\sum_{j=0}^{M} q_j^2} = \cos\!\left(\frac{\pi}{M+2}\right).
\end{equation}
Define the degree-$M$ non-negative cosine polynomial
\begin{equation}
P_M(\vartheta) \equiv \frac{\left|\sum_{j=0}^{M} q_j e^{\mathrm{i}j\vartheta}\right|^2}{\sum_{j=0}^{M} q_j^2}
= 1 + 2\sum_{m=1}^{M} r_m\cos(m\vartheta) \ge 0,
\end{equation}
which obeys $\frac{1}{2\pi}\int_0^{2\pi} P_M\,\mathrm{d}\vartheta = 1$ and $r_1 = \cos\bigl(\frac{\pi}{M+2}\bigr)$. Now construct the pure odd-mode trial polynomial $S_M \in \mathcal{T}_M$:
\begin{equation}
S_M(\vartheta) \equiv \frac{P_M(\vartheta) - P_M(\vartheta - \pi)}{4\cos\!\left(\dfrac{\pi}{M+2}\right)}
= \frac{1}{\cos\!\left(\dfrac{\pi}{M+2}\right)}\sum_{\substack{1 \le m \le M \\ m\text{ odd}}} r_m\cos(m\vartheta).
\end{equation}
Using $\cos(\vartheta - \pi) = -\cos\vartheta$ and shift invariance confirms the normalization $\frac{1}{\pi}\int_0^{2\pi} S_M\cos\vartheta\,\mathrm{d}\vartheta = \frac{2 r_1 + 2 r_1}{4 r_1} = 1$. Since $P_M \ge 0$, the triangle inequality $|P_M(\vartheta) - P_M(\vartheta - \pi)| \le P_M(\vartheta) + P_M(\vartheta - \pi)$ yields
\begin{equation}
\frac{1}{\pi}\int_0^{2\pi} |S_M(\vartheta)|\,\mathrm{d}\vartheta
\le \frac{\frac{1}{\pi}\int_0^{2\pi} P_M(\vartheta)\,\mathrm{d}\vartheta + \frac{1}{\pi}\int_0^{2\pi} P_M(\vartheta - \pi)\,\mathrm{d}\vartheta}{4\cos\!\left(\frac{\pi}{M+2}\right)}
= \frac{1}{\cos\!\left(\frac{\pi}{M+2}\right)}.
\end{equation}
Because the infimum $C_y^{(M)}$ cannot exceed the objective value of any admissible trial function, combining the lower and upper bounds yields \eqref{eq:mm_sandwich}.

The strict lower bound extends immediately to arbitrary non-slender wavenumbers $\kappa \in (0, 1)$ and arbitrary radial order $N \ge 2$. For any 2D admissible flow field obeying \eqref{eq:mm_strain}, the traceless condition $\dot{\gamma}_{rr} + \dot{\gamma}_{\theta\theta} = -\dot{\gamma}_{zz}$ and the Cauchy--Schwarz inequality yield
\begin{equation}
\dot{\gamma}
\ge \sqrt{\frac{1}{2}\left[\frac{1}{2}\bigl(\dot{\gamma}_{rr} + \dot{\gamma}_{\theta\theta}\bigr)^2 + \dot{\gamma}_{zz}^2\right]}
= \frac{\sqrt{3}}{2}|\dot{\gamma}_{zz}|.
\end{equation}
In dimensionless variables (scaling velocities by $u_c$ so that $\tilde{f}_m(0) = 0$ and $\kappa_m\tilde{f}_m(1) = -\hat{w}_{m,1}$), radial integration yields $\int_0^1 \tilde{\dot{\gamma}}\,2\xi\,\mathrm{d}\xi \ge \sqrt{3}\bigl|\int_0^1 \tilde{\dot{\gamma}}_{zz}\,\xi\,\mathrm{d}\xi\bigr| = 2\sqrt{3}|S(\vartheta)|$, and hence $C_y^{(M,N)}(\kappa) \ge C_y^{(M)} > \sqrt{3}$ for all $\kappa \in (0, 1)$ and all $(M, N)$. Together with monotonicity from conforming subspace nesting, the 2D static threshold converges monotonically to a finite limit as $(M, N) \to \infty$.

\section{Body-fitted variable-boundary static variational operator}
\label{app:body_fitted}

To test the fixed-domain and small-slope assumptions, introduce dimensionless cylindrical coordinates $\hat{r} \equiv r/R_0$, $\hat{z} \equiv \tilde{z}/R_0$ and consider an arbitrary finite-amplitude even-symmetric interface
\begin{equation}
\widetilde{R}(\vartheta) \equiv \frac{R(\tilde{z})}{R_0} = \frac{\bar{R}}{R_0} + \sum_{p=1}^{M} \alpha_p\cos(p\vartheta),
\qquad
\frac{\bar{R}}{R_0} = \sqrt{1 - \frac{1}{2}\sum_{p=1}^{M} \alpha_p^2},
\end{equation}
where the mean radius $\bar{R}$ enforces exact volume conservation over one wavelength. Introducing the body-fitted radial coordinate $\zeta \equiv r/R(\tilde{z}) = \hat{r}/\widetilde{R}(\vartheta) \in [0, 1]$ maps the curved physical domain onto the rectangle $(\zeta, \vartheta) \in [0, 1]\times[0, \pi]$.

Writing $\partial_{\hat{z}} = \kappa\partial_\vartheta$, the exact dimensionless total curvature and surface energy are
\begin{equation}
\tilde{\kappa}_{\mathrm{cur}} = \frac{1}{\widetilde{R}\sqrt{1 + \widetilde{R}_{\hat{z}}^2}} - \frac{\widetilde{R}_{\hat{z}\hat{z}}}{(1 + \widetilde{R}_{\hat{z}}^2)^{3/2}},
\qquad
\widetilde{E}_s = \frac{2}{\pi}\int_0^\pi \widetilde{R}\sqrt{1 + \widetilde{R}_{\hat{z}}^2}\,\mathrm{d}\vartheta.
\end{equation}
For each virtual interfacial mode $m = 1, \dots, M$ (retaining both odd and even modes to permit crest--trough asymmetry), define $\chi_m(\vartheta) \equiv \cos(m\vartheta) - \frac{\alpha_m}{2\bar{R}/R_0}$. Taking the variation of $\widetilde{E}_s$ and integrating by parts yields the exact nonlinear generalized capillary driving force:
\begin{equation}
F_m \equiv -\frac{\partial\widetilde{E}_s}{\partial\alpha_m}
= -\frac{2}{\pi}\int_0^\pi \widetilde{R}(\vartheta)\,\tilde{\kappa}_{\mathrm{cur}}(\vartheta)\,\chi_m(\vartheta)\,\mathrm{d}\vartheta.
\end{equation}

On the curved free surface $\zeta = 1$, each virtual modal velocity $\hat{\alpha}_m$ satisfies the exact dimensionless flux condition $-\partial_{\hat{z}}\Psi_m^{\mathrm{surf}}(\vartheta) = \widetilde{R}(\vartheta)\chi_m(\vartheta)$. By volume conservation, the right-hand side has zero mean on $[0, \pi]$; expanding $\widetilde{R}(\vartheta)\chi_m(\vartheta)$ as a finite cosine series and integrating term by term gives the exact boundary streamfunction $\Psi_m^{\mathrm{surf}}(\vartheta)$. We then form the body-fitted dimensionless Stokes streamfunction
\begin{equation}
\tilde{\psi}(\zeta, \vartheta)
= \sum_{m=1}^{M}\hat{\alpha}_m\,\zeta^2\,\Psi_m^{\mathrm{surf}}(\vartheta)
+ \sum_{m=1}^{M}\sum_{j=2}^{N} B_{m,j}\,h_j(\zeta)\sin(m\vartheta),
\end{equation}
using shifted-Legendre weighted even polynomials $h_j(\zeta) = \zeta^2(1-\zeta^2)P_{j-2}(2\zeta^2 - 1)$ ($j = 2, \dots, N$, where $P_k$ denotes the Legendre polynomial) for the internal radial basis. Because $h_j(1) = 0$, the internal amplitudes $B_{m,j}$ leave the normal flux across the exact curved boundary unchanged; meanwhile, no linearized small-slope zero-shear constraint is imposed on $h_j$, allowing the Duvaut--Lions variational inequality on the curved domain to enforce the true curved-surface shear-free boundary condition naturally in weak form.

Using the coordinate chain rule $\partial_{\hat{r}} = \frac{1}{\widetilde{R}}\partial_\zeta$ and $\partial_{\hat{z}}\big|_{\hat{r}} = \partial_{\hat{z}}\big|_\zeta - \zeta\frac{\widetilde{R}_{\hat{z}}}{\widetilde{R}}\partial_\zeta$, all four physical strain-rate components are assembled analytically from $\tilde{\psi}$, satisfying pointwise incompressibility $\tilde{\dot{\gamma}}_{rr} + \tilde{\dot{\gamma}}_{\theta\theta} + \tilde{\dot{\gamma}}_{zz} \equiv 0$ identically. Collecting all unknown virtual velocity components into $\hat{\bm{w}} \equiv (\hat{\alpha}_1, \dots, \hat{\alpha}_M,\allowbreak B_{1,2}, \dots, B_{M,N})^{\mathrm{T}}$, we minimize the dimensionless plastic dissipation $J(\hat{\bm{w}}) = \frac{2}{\pi}\int_0^\pi\int_0^1 \tilde{\dot{\gamma}}\,\widetilde{R}(\vartheta)^2\zeta\,\mathrm{d}\zeta\,\mathrm{d}\vartheta$ subject to unit capillary release power $\sum_{m=1}^{M} F_m\hat{\alpha}_m = 1$ using the same IRLS convex solver. The reciprocal of the minimum gives the exact curved-interface static critical plastocapillary number $Y_c^{\mathrm{exact}} = 1/J_{\mathrm{opt}}$.

\bibliographystyle{plainnat}
\bibliography{references}

@article{Rayleigh1878,
  author  = {Rayleigh, Lord},
  title   = {On the instability of jets},
  journal = {Proceedings of the London Mathematical Society},
  volume  = {s1-10},
  number  = {1},
  pages   = {4--13},
  year    = {1878},
  doi     = {10.1112/plms/s1-10.1.4}
}

@article{Rayleigh1892,
  author  = {Rayleigh, Lord},
  title   = {On the instability of a cylinder of viscous liquid under capillary force},
  journal = {Philosophical Magazine Series 5},
  volume  = {34},
  number  = {207},
  pages   = {145--154},
  year    = {1892},
  doi     = {10.1080/14786449208620301}
}

@article{Weber1931,
  author  = {Weber, Constantin},
  title   = {Zum {Z}erfall eines {F}l{\"u}ssigkeitsstrahles},
  journal = {ZAMM -- Zeitschrift f{\"u}r Angewandte Mathematik und Mechanik},
  volume  = {11},
  number  = {2},
  pages   = {136--154},
  year    = {1931},
  doi     = {10.1002/zamm.19310110207}
}

@book{Chandrasekhar1961,
  author    = {Chandrasekhar, Subrahmanyan},
  title     = {Hydrodynamic and Hydromagnetic Stability},
  publisher = {Clarendon Press},
  address   = {Oxford},
  year      = {1961}
}

@article{Yuen1968,
  author  = {Yuen, Man-Chuen},
  title   = {Non-linear capillary instability of a liquid jet},
  journal = {Journal of Fluid Mechanics},
  volume  = {33},
  number  = {1},
  pages   = {151--163},
  year    = {1968},
  doi     = {10.1017/S0022112068002429}
}

@article{Lafrance1975,
  author  = {Lafrance, Pierre},
  title   = {Nonlinear breakup of a laminar liquid jet},
  journal = {Physics of Fluids},
  volume  = {18},
  number  = {4},
  pages   = {428--432},
  year    = {1975},
  doi     = {10.1063/1.861168}
}

@article{Chaudhary1980a,
  author  = {Chaudhary, K. C. and Redekopp, L. G.},
  title   = {The nonlinear capillary instability of a liquid jet. {P}art 1. {T}heory},
  journal = {Journal of Fluid Mechanics},
  volume  = {96},
  number  = {2},
  pages   = {257--274},
  year    = {1980},
  doi     = {10.1017/S0022112080002108}
}

@article{Chaudhary1980b,
  author  = {Chaudhary, K. C. and Maxworthy, T.},
  title   = {The nonlinear capillary instability of a liquid jet. {P}art 2. {E}xperiments on jet behaviour before droplet formation},
  journal = {Journal of Fluid Mechanics},
  volume  = {96},
  number  = {2},
  pages   = {275--286},
  year    = {1980},
  doi     = {10.1017/S002211208000211X}
}

@article{Eggers1993,
  author  = {Eggers, Jens},
  title   = {Universal pinching of {3D} axisymmetric free-surface flow},
  journal = {Physical Review Letters},
  volume  = {71},
  number  = {21},
  pages   = {3458--3460},
  year    = {1993},
  doi     = {10.1103/PhysRevLett.71.3458}
}

@article{Eggers1997,
  author  = {Eggers, Jens},
  title   = {Nonlinear dynamics and breakup of free-surface flows},
  journal = {Reviews of Modern Physics},
  volume  = {69},
  number  = {3},
  pages   = {865--930},
  year    = {1997},
  doi     = {10.1103/RevModPhys.69.865}
}

@book{Lin2003,
  author    = {Lin, Sung P.},
  title     = {Breakup of Liquid Sheets and Jets},
  publisher = {Cambridge University Press},
  address   = {Cambridge},
  year      = {2003},
  doi       = {10.1017/CBO9780511547096}
}

@article{Eggers2008,
  author  = {Eggers, Jens and Villermaux, Emmanuel},
  title   = {Physics of liquid jets},
  journal = {Reports on Progress in Physics},
  volume  = {71},
  number  = {3},
  pages   = {036601},
  year    = {2008},
  doi     = {10.1088/0034-4885/71/3/036601}
}

@book{Bingham1922,
  author    = {Bingham, Eugene C.},
  title     = {Fluidity and Plasticity},
  publisher = {McGraw-Hill},
  address   = {New York},
  year      = {1922}
}

@article{Herschel1926,
  author  = {Herschel, Winslow H. and Bulkley, Ronald},
  title   = {Konsistenzmessungen von {G}ummi-{B}enzoll{\"o}sungen},
  journal = {Kolloid-Zeitschrift},
  volume  = {39},
  number  = {4},
  pages   = {291--300},
  year    = {1926},
  doi     = {10.1007/BF01432034}
}

@article{Oldroyd1947,
  author  = {Oldroyd, J. G.},
  title   = {A rational formulation of the equations of plastic flow for a {B}ingham solid},
  journal = {Mathematical Proceedings of the Cambridge Philosophical Society},
  volume  = {43},
  number  = {1},
  pages   = {100--105},
  year    = {1947},
  doi     = {10.1017/S0305004100023239}
}

@book{Duvaut1976,
  author    = {Duvaut, Georges and Lions, Jacques-Louis},
  title     = {Inequalities in Mechanics and Physics},
  series    = {Grundlehren der mathematischen Wissenschaften},
  volume    = {219},
  publisher = {Springer-Verlag},
  address   = {Berlin, Heidelberg},
  year      = {1976},
  doi       = {10.1007/978-3-642-66165-5}
}

@article{Balmforth1999,
  author  = {Balmforth, Neil J. and Craster, Richard V.},
  title   = {A consistent thin-layer theory for {B}ingham plastics},
  journal = {Journal of Non-Newtonian Fluid Mechanics},
  volume  = {84},
  number  = {1},
  pages   = {65--81},
  year    = {1999},
  doi     = {10.1016/S0377-0257(98)00133-5}
}

@article{Saramito2009,
  author  = {Saramito, Pierre},
  title   = {A new elastoviscoplastic model based on the {H}erschel--{B}ulkley viscoplastic model},
  journal = {Journal of Non-Newtonian Fluid Mechanics},
  volume  = {158},
  number  = {1--3},
  pages   = {154--161},
  year    = {2009},
  doi     = {10.1016/j.jnnfm.2008.12.001}
}

@article{Balmforth2014,
  author  = {Balmforth, Neil J. and Frigaard, Ian A. and Ovarlez, Guillaume},
  title   = {Yielding to stress: Recent developments in viscoplastic fluid mechanics},
  journal = {Annual Review of Fluid Mechanics},
  volume  = {46},
  pages   = {121--146},
  year    = {2014},
  doi     = {10.1146/annurev-fluid-010313-141424}
}

@article{Coussot2014,
  author  = {Coussot, Philippe},
  title   = {Yield stress fluid flows: {A} review of experimental data},
  journal = {Journal of Non-Newtonian Fluid Mechanics},
  volume  = {211},
  pages   = {31--49},
  year    = {2014},
  doi     = {10.1016/j.jnnfm.2014.05.006}
}

@article{Bonn2017,
  author  = {Bonn, Daniel and Denn, Morton M. and Berthier, Ludovic and Divoux, Thibaut and Manneville, S{\'e}bastien},
  title   = {Yield stress materials in soft condensed matter},
  journal = {Reviews of Modern Physics},
  volume  = {89},
  number  = {3},
  pages   = {035005},
  year    = {2017},
  doi     = {10.1103/RevModPhys.89.035005}
}

@article{Balmforth2025,
  author  = {Balmforth, Neil J. and Hewitt, Duncan R.},
  title   = {The implications of a fluid yield stress},
  journal = {Journal of Fluid Mechanics},
  volume  = {1011},
  pages   = {P1},
  year    = {2025},
  doi     = {10.1017/jfm.2025.343}
}

@article{Doshi2003,
  author  = {Doshi, Pankaj and Suryo, Ronald and Yildirim, Ozgur E. and McKinley, Gareth H. and Basaran, Osman A.},
  title   = {Scaling in pinch-off of generalized {N}ewtonian fluids},
  journal = {Journal of Non-Newtonian Fluid Mechanics},
  volume  = {113},
  number  = {1},
  pages   = {1--27},
  year    = {2003},
  doi     = {10.1016/S0377-0257(03)00081-8}
}

@article{McKinley2005,
  author  = {McKinley, Gareth H.},
  title   = {Visco-elasto-capillary thinning and break-up of complex fluids},
  journal = {Rheology Reviews},
  volume  = {2005},
  pages   = {1--48},
  year    = {2005}
}

@article{Suryo2006,
  author  = {Suryo, Ronald and Basaran, Osman A.},
  title   = {Local dynamics during pinch-off of liquid threads of power law fluids: Scaling analysis and self-similarity},
  journal = {Journal of Non-Newtonian Fluid Mechanics},
  volume  = {138},
  number  = {2--3},
  pages   = {134--160},
  year    = {2006},
  doi     = {10.1016/j.jnnfm.2006.04.008}
}

@article{Smith2010,
  author  = {Smith, Michael I. and Besseling, Rut and Cates, Michael E. and Bertola, Volfango},
  title   = {Dilatancy in the flow and fracture of stretched colloidal suspensions},
  journal = {Nature Communications},
  volume  = {1},
  pages   = {114},
  year    = {2010},
  doi     = {10.1038/ncomms1119}
}

@article{Roche2011,
  author  = {Roch{\'e}, Matthieu and Kellay, Hamid and Stone, Howard A.},
  title   = {Heterogeneity and the role of normal stresses during the extensional thinning of non-{B}rownian shear-thickening fluids},
  journal = {Physical Review Letters},
  volume  = {107},
  number  = {13},
  pages   = {134503},
  year    = {2011},
  doi     = {10.1103/PhysRevLett.107.134503}
}

@article{Coussot2005,
  author  = {Coussot, Philippe and Gaulard, Franck},
  title   = {Gravity flow instability of viscoplastic materials: The ketchup drip},
  journal = {Physical Review E},
  volume  = {72},
  number  = {3},
  pages   = {031409},
  year    = {2005},
  doi     = {10.1103/PhysRevE.72.031409}
}

@article{Niedzwiedz2009,
  author  = {Nied{\'z}wied{\'z}, Katarzyna and Arnolds, Oliver and Willenbacher, Norbert and Brummer, R{\"u}diger},
  title   = {How to characterize yield stress fluids with capillary breakup extensional rheometry ({CaBER})?},
  journal = {Applied Rheology},
  volume  = {19},
  number  = {4},
  pages   = {41969},
  year    = {2009},
  doi     = {10.1515/arh-2009-0013}
}

@article{Balmforth2010a,
  author  = {Balmforth, Neil J. and Dubash, Neville and Slim, Anja C.},
  title   = {Extensional dynamics of viscoplastic filaments: {I}. {L}ong-wave approximation and the {R}ayleigh instability},
  journal = {Journal of Non-Newtonian Fluid Mechanics},
  volume  = {165},
  number  = {19--20},
  pages   = {1139--1146},
  year    = {2010},
  doi     = {10.1016/j.jnnfm.2010.05.006}
}

@article{Balmforth2010b,
  author  = {Balmforth, Neil J. and Dubash, Neville and Slim, Anja C.},
  title   = {Extensional dynamics of viscoplastic filaments: {II}. {D}rips and bridges},
  journal = {Journal of Non-Newtonian Fluid Mechanics},
  volume  = {165},
  number  = {19--20},
  pages   = {1147--1160},
  year    = {2010},
  doi     = {10.1016/j.jnnfm.2010.06.004}
}

@article{German2010,
  author  = {German, G. and Bertola, V.},
  title   = {Formation of viscoplastic drops by capillary breakup},
  journal = {Physics of Fluids},
  volume  = {22},
  number  = {3},
  pages   = {033101},
  year    = {2010},
  doi     = {10.1063/1.3339783}
}

@article{Martinie2013,
  author  = {Martinie, Laetitia and Buggisch, Hans and Willenbacher, Norbert},
  title   = {Apparent elongational yield stress of soft matter},
  journal = {Journal of Rheology},
  volume  = {57},
  number  = {2},
  pages   = {627--646},
  year    = {2013},
  doi     = {10.1122/1.4789785}
}

@article{Aytouna2013,
  author  = {Aytouna, Mounir and Paredes, Jose and Shahidzadeh-Bonn, Noushine and Moulinet, S{\'e}bastien and Wagner, Christian and Amarouchene, Yacine and Eggers, Jens and Bonn, Daniel},
  title   = {Drop formation in non-{N}ewtonian fluids},
  journal = {Physical Review Letters},
  volume  = {110},
  number  = {3},
  pages   = {034501},
  year    = {2013},
  doi     = {10.1103/PhysRevLett.110.034501}
}

@article{Louvet2014,
  author  = {Louvet, Nicolas and Bonn, Daniel and Kellay, Hamid},
  title   = {Nonuniversality in the pinch-off of yield stress fluids: Role of nonlocal rheology},
  journal = {Physical Review Letters},
  volume  = {113},
  number  = {21},
  pages   = {218302},
  year    = {2014},
  doi     = {10.1103/PhysRevLett.113.218302}
}

@article{Jalaal2019,
  author  = {Jalaal, Maziyar and Klein Schaarsberg, Martin and Visser, Claas-Willem and Lohse, Detlef},
  title   = {Laser-induced forward transfer of viscoplastic fluids},
  journal = {Journal of Fluid Mechanics},
  volume  = {880},
  pages   = {497--513},
  year    = {2019},
  doi     = {10.1017/jfm.2019.731}
}

@article{Shemilt2022,
  author  = {Shemilt, James D. and Horsley, Alexander and Jensen, Oliver E. and Thompson, Alice B. and Whitfield, Carl A.},
  title   = {Surface-tension-driven evolution of a viscoplastic liquid coating the interior of a cylindrical tube},
  journal = {Journal of Fluid Mechanics},
  volume  = {944},
  pages   = {A22},
  year    = {2022},
  doi     = {10.1017/jfm.2022.479}
}

@article{Moschopoulos2023,
  author  = {Moschopoulos, Pantelis and Kouni, Eleni and Psaraki, Kalliopi and Dimakopoulos, Yannis and Tsamopoulos, John},
  title   = {Dynamics of elastoviscoplastic filament stretching},
  journal = {Soft Matter},
  volume  = {19},
  number  = {25},
  pages   = {4717--4736},
  year    = {2023},
  doi     = {10.1039/D3SM00143A}
}

@article{vanderKolk2023,
  author  = {van der Kolk, Jesse and Tieman, Dani{\"e}l and Jalaal, Maziyar},
  title   = {Viscoplastic lines: printing a single filament of yield stress material on a surface},
  journal = {Journal of Fluid Mechanics},
  volume  = {958},
  pages   = {A34},
  year    = {2023},
  doi     = {10.1017/jfm.2023.118}
}

@article{Shemilt2026,
  author  = {Shemilt, James D. and Balmforth, Neil J.},
  title   = {Rayleigh--{P}lateau instability of an elasto-viscoplastic filament},
  journal = {Journal of Non-Newtonian Fluid Mechanics},
  volume  = {350},
  pages   = {105641},
  year    = {2026},
  doi     = {10.1016/j.jnnfm.2026.105641}
}

@article{Lewis2006,
  author  = {Lewis, Jennifer A.},
  title   = {Direct ink writing of {3D} functional materials},
  journal = {Advanced Functional Materials},
  volume  = {16},
  number  = {17},
  pages   = {2193--2204},
  year    = {2006},
  doi     = {10.1002/adfm.200600434}
}

@article{MBarki2017,
  author  = {M'Barki, Amin and Bocquet, Lyd{\'e}ric and Stevenson, Adam},
  title   = {Linking rheology and printability for dense and strong ceramics by direct ink writing},
  journal = {Scientific Reports},
  volume  = {7},
  pages   = {6017},
  year    = {2017},
  doi     = {10.1038/s41598-017-06115-0}
}

@article{Nelson2019,
  author  = {Nelson, Arif Z. and Schweizer, Kenneth S. and Rauzan, Brittany M. and Nuzzo, Ralph G. and Vermant, Jan and Ewoldt, Randy H.},
  title   = {Designing and transforming yield-stress fluids},
  journal = {Current Opinion in Solid State and Materials Science},
  volume  = {23},
  number  = {5},
  pages   = {100758},
  year    = {2019},
  doi     = {10.1016/j.cossms.2019.06.002}
}

@article{Bercovier1980,
  author  = {Bercovier, Michel and Engelman, Michael},
  title   = {A finite-element method for incompressible non-{N}ewtonian flows},
  journal = {Journal of Computational Physics},
  volume  = {36},
  number  = {3},
  pages   = {313--326},
  year    = {1980},
  doi     = {10.1016/0021-9991(80)90163-1}
}

@article{Papanastasiou1987,
  author  = {Papanastasiou, Tasos C.},
  title   = {Flows of materials with yield},
  journal = {Journal of Rheology},
  volume  = {31},
  number  = {5},
  pages   = {385--404},
  year    = {1987},
  doi     = {10.1122/1.549926}
}

@article{Frigaard2005,
  author  = {Frigaard, Ian A. and Nouar, Ch{\'e}rif},
  title   = {On the usage of viscosity regularisation methods for visco-plastic fluid flow computation},
  journal = {Journal of Non-Newtonian Fluid Mechanics},
  volume  = {127},
  number  = {1},
  pages   = {1--26},
  year    = {2005},
  doi     = {10.1016/j.jnnfm.2005.01.003}
}

@incollection{Glowinski2011,
  author    = {Glowinski, Roland and Wachs, Anthony},
  title     = {On the numerical simulation of viscoplastic fluid flow},
  booktitle = {Handbook of Numerical Analysis},
  volume    = {16},
  pages     = {483--717},
  publisher = {Elsevier},
  year      = {2011},
  doi       = {10.1016/B978-0-444-53047-9.00006-X}
}

@article{Bleyer2015,
  author  = {Bleyer, J{\'e}r{\'e}my and Maillard, Mathilde and de Buhan, Patrick and Coussot, Philippe},
  title   = {Efficient numerical computations of yield stress fluid flows using second-order cone programming},
  journal = {Computer Methods in Applied Mechanics and Engineering},
  volume  = {283},
  pages   = {599--614},
  year    = {2015},
  doi     = {10.1016/j.cma.2014.10.008}
}

@article{Chaparian2017,
  author  = {Chaparian, Emad and Frigaard, Ian A.},
  title   = {Yield limit analysis of particle motion in a yield-stress fluid},
  journal = {Journal of Fluid Mechanics},
  volume  = {819},
  pages   = {311--351},
  year    = {2017},
  doi     = {10.1017/jfm.2017.151}
}

@article{Saramito2017,
  author  = {Saramito, Pierre and Wachs, Anthony},
  title   = {Progress in numerical simulation of yield stress fluid flows},
  journal = {Rheologica Acta},
  volume  = {56},
  number  = {3},
  pages   = {211--230},
  year    = {2017},
  doi     = {10.1007/s00397-016-0985-9}
}

@article{Brown2014,
  author  = {Brown, Eric and Jaeger, Heinrich M.},
  title   = {Shear thickening in concentrated suspensions: phenomenology, mechanisms and relations to jamming},
  journal = {Reports on Progress in Physics},
  volume  = {77},
  number  = {4},
  pages   = {046602},
  year    = {2014},
  doi     = {10.1088/0034-4885/77/4/046602}
}

@article{Wyart2014,
  author  = {Wyart, Matthieu and Cates, Michael E.},
  title   = {Discontinuous shear thickening without inertia in dense non-{B}rownian suspensions},
  journal = {Physical Review Letters},
  volume  = {112},
  number  = {9},
  pages   = {098302},
  year    = {2014},
  doi     = {10.1103/PhysRevLett.112.098302}
}

@article{Fejer1916,
  author  = {Fej{\'e}r, Leopold},
  title   = {{\"U}ber trigonometrische {P}olynome},
  journal = {Journal f{\"u}r die reine und angewandte Mathematik},
  volume  = {146},
  pages   = {53--82},
  year    = {1916},
  doi     = {10.1515/crll.1916.146.53}
}

\end{document}